\def\buildarxiv{}
\newif\ifsupplementbuild
\newif\ifarxivbuild
\newif\ifpaperbuild
\ifdefined\buildsupplement \supplementbuildtrue
\else\ifdefined\buildarxiv \arxivbuildtrue
\else \paperbuildtrue
\fi\fi

\ifsupplementbuild
\documentclass[review,hidelinks,onefignum,onetabnum,supplement]{siamart251216}
\else\ifarxivbuild
\documentclass[hidelinks,onefignum,onetabnum,nohypdvips]{siamart251216}
\else
\documentclass[review,hidelinks,onefignum,onetabnum,nohypdvips]{siamart251216}
\fi\fi
\ifpdf
\DeclareGraphicsExtensions{.eps,.pdf,.png,.jpg}
\else
\DeclareGraphicsExtensions{.eps}
\fi

\newsiamremark{example}{Example}
\newsiamremark{remark}{Remark}
\newsiamremark{hypothesis}{Hypothesis}
\crefname{hypothesis}{Hypothesis}{Hypotheses}
\newsiamthm{claim}{Claim}
\newsiamremark{fact}{Fact}
\crefname{fact}{Fact}{Facts}

\ifarxivbuild
\usepackage[disable]{todonotes}
\else
\usepackage{todonotes}
\fi

\headers{Fusing DG-FEM Array Programs into Mega-kernels}{K. Kulkarni,
and A. Kl\"{o}ckner}

\title{Fusing DG-FEM Array Programs into Mega-kernels: An~Automatic
  Code Generation Approach
  \thanks{Submitted to the editors DATE.
    \funding{This work was funded by the US National Science Foundation under
      awards SHF-1911019 and OAC-1931577, by the US Department of
      Energy under award
      number DE-NA0003963, as well as by the Siebel School of Computing and Data
Science at the University of Illinois at Urbana-Champaign}}}

\author{Kaushik G Kulkarni\thanks{Siebel School of Computing and Data Science,
    University of Illinois at Urbana-Champaign, Urbana, IL
  (\email{kgk2@illinois.edu}, \url{http://kaushikcfd.github.io/}).}
  \and Andreas Kl\"{o}ckner\thanks{Siebel School of Computing and Data Science,
    University of Illinois at Urbana-Champaign, Urbana, IL
  (\email{andreask@illinois.edu}, \url{http://andreask.cs.illinois.edu/}).}
}

\ifpdf
\hypersetup{
  pdftitle={Fusing DG-FEM Array Programs into Mega-kernels:
  An~Automatic Code Generation Approach},
  pdfauthor={K. Kulkarni, and A. Kl\"{o}ckner}
}
\fi

\ifsupplementbuild
\else\ifpaperbuild
\fi\fi
\ifarxivbuild
  \newcommand{\suppref}[1]{Appendix~\ref{#1}}
\else
  \newcommand{\suppref}[1]{Section~\ref{supplement-#1} of the supplementary material}
\fi
\ifsupplementbuild
  \newcommand{\mainref}[1]{\ref{main-#1} of the main paper}
  
\else
  \newcommand{\mainref}[1]{\ref{#1}}
  
\fi

\usepackage{listings}
\usepackage{tikz}
\usepackage{pgfplots}
\usepackage[noend]{algpseudocode}
\usepackage{booktabs}
\usepackage{amsfonts}
\usepackage{subcaption}
\usetikzlibrary{math,arrows.meta,positioning,patterns,calc}
\pgfplotsset{compat=1.18}
\usepgfplotslibrary{groupplots}
\usepackage{enumitem}
\setlist[itemize]{label=$\bullet$}
\setlist[enumerate]{label=\arabic*.}
\setlist[description]{font=\normalfont\itshape\space}

\definecolor{codegreen}{rgb}{0,0.6,0}
\definecolor{codegray}{rgb}{0.5,0.5,0.5}
\definecolor{codeblue}{rgb}{0,0,0.5}
\definecolor{codepurple}{rgb}{0.58,0,0.82}
\definecolor{darkgreen}{rgb}{0.0, 0.2, 0.13}

\lstdefinelanguage{diff}{
    basicstyle=\ttfamily\small,
    morecomment=[f][\color{grey}]{@@},
    morecomment=[f][\color{darkgreen}]{+\ },
    morecomment=[f][\color{red}]{-\ },
}

\DeclareFixedFont{\ttb}{T1}{txtt}{bx}{n}{8.5pt} 
\DeclareFixedFont{\ttm}{T1}{txtt}{m}{n}{8.5pt}  
\lstdefinestyle{pythonstyle}{
  language=python,
  deletekeywords={int},
  commentstyle=\color{codegreen},
  keywordstyle=\ttb\color{codeblue},
  numberstyle=\tiny\color{codegray},
  stringstyle=\color{codepurple},
  basicstyle=\ttm,
  breakatwhitespace=false,
  breaklines=true,
  captionpos=b,
  keepspaces=true,
  showspaces=false,
  showstringspaces=false,
  showtabs=false,
  tabsize=2,
  literate={-}{{\ttm\char45}}1,
  escapeinside={(*@}{@*)}
}

\lstdefinestyle{bnfstyle}{
  language=Python,
  deletekeywords={list},
  basicstyle=\ttm,
  keywordstyle=\ttm,
  breakatwhitespace=false,
  breaklines=true,
  captionpos=b,
  keepspaces=true,
  showspaces=false,
  showstringspaces=false,
  showtabs=false,
  tabsize=2,
  escapeinside={(*@}{@*)}
}

\lstdefinestyle{diffstyle}{
  language=diff,
  deletekeywords={list},
  basicstyle=\ttm,
  keywordstyle=\ttm,
  breakatwhitespace=false,
  breaklines=true,
  captionpos=b,
  keepspaces=true,
  showspaces=false,
  showstringspaces=false,
  showtabs=false,
  tabsize=2,
  escapeinside={(*@}{@*)}
}

\allowdisplaybreaks

\newcommand{\preds}{\operatorname{Preds}}

\newcommand{\argmin}{\operatorname{argmin}}

\begin{document}

\maketitle

\ifsupplementbuild\else

\begin{abstract}
  Discontinuous Galerkin finite element method (DG-FEM) solvers can be expressed
  as array programs that preserve much of the high-level
  structure of their numerical algorithms. Such programs primarily use array
  arithmetic, gather, and Einstein summation (``einsum'') operations.

  When we implement such high-level solvers in popular array programming
  frameworks, including \textsc{JAX} and \textsc{CuPy}, we find that their
  performance is poor relative to, e.g., handwritten CUDA implementations, with
  performance gaps of more than an order of magnitude in some cases, on identical
  hardware. We view this issue in the context of program transformation. From
  this angle, these gaps arise because of the transformation and execution
  strategies employed by array frameworks that yield suboptimal kernel fusion,
  loop transformations, and parallelization for the class of DG-FEM array
  programs.

  We propose a transformation strategy that accepts a directed acyclic graph
  (DAG) of array expressions representing the solver and lowers it to
  high-performance GPU kernel code. The strategy has five stages. First, a term
  rewriting pass fuses inverse mass matrix application with face-mass and local
  derivative operations.
  Second, a materialization strategy ensures that each materialized node contains at most
  one unmaterialized einsum node. Third, indirection fusion combines successive
  indirections. Fourth, kernel fusion matches each kernel to a batched
  einsum. Finally, a database guides the selection of high-performance
  loop-transformation and work-division strategies.

  We evaluate wave, Euler, and Maxwell DG-FEM operators at polynomial degrees
  1--4 on NVIDIA Titan V and H200 GPUs, achieving geometric-mean speedups of
  $9.4\times$ over \textsc{JAX} and $25.1\times$ over \textsc{CuPy}. For the
  wave operator, the geomean throughput ratio relative to hand-tuned
  \textsc{libParanumal} is $0.97\times$ across all four degrees and both GPUs.
\end{abstract}

\begin{keywords}
  Array Compilers, Domain Specific Language, Finite Element Method
\end{keywords}

\begin{MSCcodes}
  65Y10, 65M60, 65Y05
\end{MSCcodes}

\section{Introduction}\label{sec:introduction}

Production solvers for partial differential equations (PDEs) are typically
implemented in lower-level languages such as \textsc{Fortran}, \textsc{C}, and
\textsc{CUDA}. Examples include frameworks such as MFEM~\cite{mfem2021anderson},
deal.II~\cite{arndt2021deal}, Nek5000~\cite{fischer2007nek5000}, and
NekRS~\cite{fischer2022nekrs} for finite element methods (FEM),
Clawpack~\cite{mandli2016clawpack} for finite volume methods (FVM), and
FMMLIB~\cite{ho2012libfmm} for integral equation methods. To optimize
performance, these frameworks often incorporate algebraic and loop
transformations specific to the numerical method and PDE being solved without
exposing those transformations explicitly.
For lack of domain knowledge facilitating these transformations,
general-purpose compilers like GCC and Clang do not implement them,
for example because their profitability is not guaranteed in a broader setting.
On the other hand, forcing computational scientists to implementing these
solvers in lower-level languages while manually accounting for these transformations
can hinder their productivity, for example by requiring them to account for
multiple levels of abstraction (e.g., mathematical \emph{and} performance-oriented)
at the same time.

Computational science frameworks based on the principle of
\textit{separation of concerns} have gained popularity because they let domain
experts focus on the numerical method rather than execution details. This has
led to the development of domain-specific languages (DSLs) tailored to
specific numerical methods. Examples include
\textsc{Firedrake}~\cite{rathgeber2016firedrake} for FEM solvers and
\textsc{Psyclone}~\cite{kavcic2020lfric} and
\textsc{Devito}~\cite{lange2016devito} for finite difference method (FDM)
solvers. These frameworks typically provide a concise grammar for a targeted
numerical method. Programs expressed in this grammar are then compiled to a
domain-specific abstract data type encoding the computation, called an
intermediate representation (IR). This IR is subsequently compiled to
high-performance binaries after applying transformations that are profitable for
the numerical method at hand. However, the domain-specific nature of these IRs
hinders computational scientists from composing these numerical methods with
other computations. For instance, Cisneros et al.~\cite{cisneros2022flow}
introduce complex thermochemistry terms within fluid solvers. Hence, a need
arises for general-purpose IRs that seamlessly compose numerics from various
domains.

An IR based on $n$-dimensional arrays can mitigate some of these composability
challenges by providing a common representation for computations across
numerical methods. Such a representation is well suited to physical simulations,
in which $n$-dimensional arrays are a fundamental data structure and array
operations can express a wide range of computational patterns. For example,
stencil operations in FDM can be expressed using the \textit{slice} operator,
flux computations in FVM can be expressed using \textit{advanced indexing} on
the arrays, and quadrature rules in FEM can be expressed using \textit{Einstein
summation}.

\textsc{APL}~\cite{iverson1962programming} and
\textsc{NumPy}~\cite{harris2020array} are popular implementations of the
array-programming paradigm. When implementations execute array operations
\emph{eagerly} and store each intermediate array in global memory, this can bottleneck
performance due to repeated global-memory accesses.
\textit{Lazy evaluation}\footnote{Sometimes also referred to as \emph{delayed} or \emph{deferred execution}},
in which computations are staged into an IR for later execution,
can be used to help address this issue.
Systems such as \textsc{Bohrium}~\cite{kristensen2016fusion},
\textsc{Theano}~\cite{theano2016}, and \textsc{JAX}~\cite{frostig2018compiling}
employ this technique.

In Figure~\ref{fig:work_advert}, we compare the throughput of an acoustics
solver implemented using general-purpose array libraries, including \textsc{JAX}
and \textsc{CuPy}~\cite{okuta2017cupy}, with that of a hand-tuned implementation
in the C++-based DG-FEM solver
\textsc{libParanumal}~\cite{chalmers4libparanumal}. We observe a substantial
performance gap between these array libraries and the hand-tuned implementation
for this workload. This gap is attributed to three key factors. First, potential
transformations, such as loop tiling, loop fusion, kernel fusion,
materialization, and constant folding, create a large search space. Second,
accurate profitability models for these transformations are not readily
available. Third, inexpensive auto-tuning strategies remain an area of active
research.

\begin{figure}
  \centering
  \begin{tikzpicture}
    \begin{axis}[
        width=0.85\linewidth,
        height=4.6cm,
        xbar,
        xmode=log,
        log basis x=10,
        xmin=1,
        xmax=100000,
        bar width=9pt,
        enlarge y limits=0.15,
        symbolic y coords={numpy,cupy,jax,this_work,libparanumal},
        ytick={numpy,cupy,jax,this_work,libparanumal},
        yticklabels={%
          \textsc{NumPy},
          \textsc{CuPy},
          \textsc{JAX},
          \textbf{This work},
        \textsc{libParanumal}},
        xlabel={FLOP throughput [Gflop/s, log scale]},
        xlabel style={font=\footnotesize},
        tick label style={font=\footnotesize},
        xmajorgrids,
        grid style={gray!25},
        ytick style={draw=none},
        bar shift=0pt,
        cycle list={%
          {blue,fill=blue!30!white,mark=none},
          {red,fill=red!30!white,mark=none},
          {brown!60!black,fill=brown!30!white,mark=none},
          {teal,fill=teal!30!white,mark=none},
        {orange!80!black,fill=orange!30!white,mark=none}},
        nodes near coords,
        point meta=rawx,
        nodes near coords style={font=\footnotesize, anchor=west,
          /pgf/number format/.cd, fixed, precision=2, zerofill=false,
        1000 sep={}},
      ]
      \addplot+ coordinates {(2.1,numpy)};
      \addplot+ coordinates {(143,cupy)};
      \addplot+ coordinates {(325,jax)};
      \addplot+ coordinates {(2927,this_work)};
      \addplot+ coordinates {(3115,libparanumal)};
    \end{axis}
  \end{tikzpicture}
  \caption{
    Measured FLOP throughput during a right-hand-side (RHS) evaluation of a
    DG-FEM-based acoustics solver on a three-dimensional tetrahedral mesh with a
    $P_4^{\mathrm{DG}}$ function space. Each bar represents the same workload
    implemented using a different array programming system. All systems, except
    \textsc{NumPy}, target an NVIDIA Titan V GPU, while, \textsc{NumPy} executes
    the computation on a 40-core Intel Xeon processor.
    \textsc{libParanumal}~\cite{chalmers4libparanumal} provides a
    state-of-the-art, hand-tuned implementation of the acoustics solver and is
    implemented using OCCA~\cite{medina2014occa}/CUDA.
  }\label{fig:work_advert}
\end{figure}
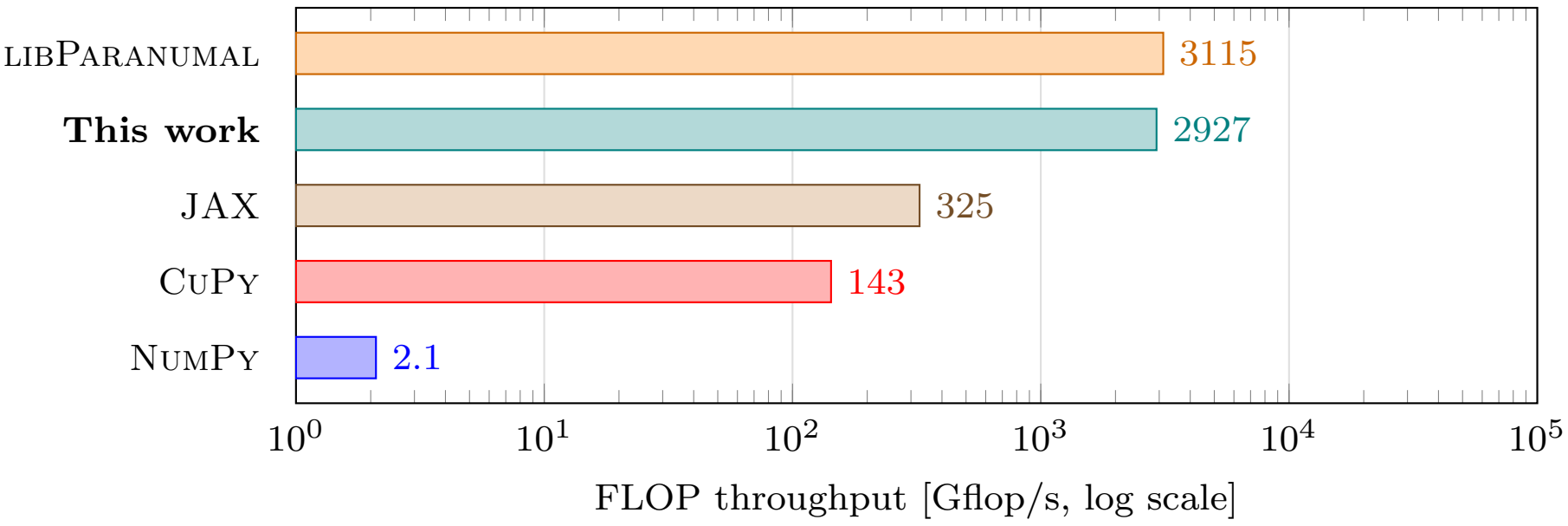

In this work, we demonstrate that suboptimal performance is not inherent to
numerical schemes expressed via high-level, composable array abstractions. We do so by
applying transformations that lower array-computation graphs traced from DG-FEM
programs into implementations that achieve performance competitive with
handwritten implementations in low-level languages. Our lowering pipeline
achieves this by fusing many array operations into GPU kernels that combine
substantial portions of the computation to reduce intermediate data transfers to
and from DRAM. In other domains, such kernels have come to be referred to as
\textit{mega-kernels}~\cite{cheng2026mpk}. We have chosen
to adopt this terminology here.

We present the five stages of our transformation strategy in
Figure~\ref{fig:intro_pipeline} using an example of an array computation
graph corresponding to the wave equation's operator. The first three stages
operate on the array computation graph, and the last two operate on the scalar
representation lowered from it. Together, they reduce the traced graph, in
which every array operation is evaluated separately, to three kernels. Each of
these kernels can be matched to a batched einsum, which
\textsc{Feinsum}~\cite{kulkarni2026feinsum} maps to high-performance
\textsc{OpenCL} code.

\providecommand{\stgRewrite}{1}
\providecommand{\stgMat}{2}
\providecommand{\stgIdx}{3}
\providecommand{\stgFuse}{4}
\providecommand{\stgDB}{5}

\DeclareRobustCommand{\stagenum}[1]{%
  \tikz[baseline=(sn.base)]\node[circle, draw=black, fill=white, text=black,
    inner sep=0.7pt, minimum size=2.1ex,
    font=\scriptsize\sffamily\bfseries] (sn) {#1};}

\begin{figure}
  \centering
  \begin{tikzpicture}[
      arr/.style={draw=black!75, line width=0.4pt},
      inp/.style={circle, draw=blue, fill=blue!10, minimum size=6mm,
        inner sep=0pt, font=\small},
      ew/.style={circle, draw=cyan!60!black, fill=cyan!12, minimum size=6mm,
        inner sep=0pt, font=\small},
      es/.style={draw=magenta, fill=magenta!10, rounded corners=2pt,
        inner sep=3pt, minimum height=6mm, font=\small},
      ga/.style={draw=orange!80!black, fill=orange!15, inner sep=3pt,
        minimum height=6mm, font=\small},
      kern/.style={draw=black!55, dashed, line width=0.5pt, fill=black!6,
        rounded corners=4pt},
      buf/.style={draw=black, fill=white, minimum size=4.5pt, inner sep=0pt},
      klabel/.style={font=\footnotesize, text=black!80, inner sep=0pt},
      ptitle/.style={font=\footnotesize, anchor=base},
      key/.style={font=\scriptsize, anchor=west, inner sep=1.5pt},
    ]

    \newcommand{\badge}[2]{\node[inner sep=0pt] at #1 {\stagenum{#2}};}

    \begin{scope}
      \node[ptitle] at (0, 0.75)
      {\textbf{(a)} Traced array computation graph};

      \node[inp] (u) at (-1.0, 0) {$u$};
      \node[inp] (v) at ( 1.0, 0) {$\mathbf{v}$};

      \node[es] (G)  at (-2.0, -0.95) {$\mathbf{G}$};
      \node[es] (D)  at ( 2.0, -0.95) {$\mathbf{D}$};
      \node[ga] (g1) at ( 0,   -0.95) {$[\,i_{\text{int}}]$};
      \node[ew] (F)  at ( 0,   -1.85) {$\mathcal{F}$};
      \node[ga] (g2) at ( 0,   -2.75) {$[\,i_{\text{all}}]$};
      \node[es] (FM) at ( 0,   -3.7)  {$\mathbf{M}_{\text{face}}$};
      \node[ew] (pl) at (-2.0, -3.7)  {$+$};
      \node[ew] (pr) at ( 2.0, -3.7)  {$+$};
      \node[es] (Ml) at (-2.0, -4.65) {$\mathbf{M}^{-1}$};
      \node[es] (Mr) at ( 2.0, -4.65) {$\mathbf{M}^{-1}$};
      \node[inp] (ol) at (-2.0, -5.6) {$\partial_t\mathbf{v}$};
      \node[inp] (or) at ( 2.0, -5.6) {$\partial_t u$};

      \foreach \a/\b in {u/G, v/D, u/g1, v/g1, g1/F, F/g2, g2/FM,
        G/pl, D/pr, FM/pl, FM/pr, pl/Ml, pr/Mr, Ml/ol, Mr/or}
      {\draw[arr,->] (\a) -- (\b);}
    \end{scope}

    \draw[->, line width=1.6pt, black!60]
    (3.0, -2.8) -- (4.0, -2.8);

    \begin{scope}[xshift=7cm]
      \node[ptitle] at (0, 0.75)
      {\textbf{(b)} Lowered into three mega-kernels};

      \draw[kern] (-2.8, -0.6) rectangle (-1.2, -1.9);
      \draw[kern] ( 1.2, -0.6) rectangle ( 2.8, -1.9);
      \draw[kern] (-0.8, -0.6) -- (0.8, -0.6) -- (0.8, -3.6) -- (2.8, -3.6)
      -- (2.8, -5.05) -- (-2.8, -5.05) -- (-2.8, -3.6) -- (-0.8, -3.6) -- cycle;

      \node[inp] (u) at (-1.0, 0) {$u$};
      \node[inp] (v) at ( 1.0, 0) {$\mathbf{v}$};

      \node[es] (G)  at (-2.0, -1.1) {$\mathbf{M}^{-1}\mathbf{G}$};
      \node[es] (D)  at ( 2.0, -1.1) {$\mathbf{M}^{-1}\mathbf{D}$};
      \node[ga] (g)  at ( 0,   -1.15) {$[\,i_{\text{fused}}]$};
      \node[ew] (F)  at ( 0,   -2.5) {$\mathcal{F}$};
      \node[es] (FM) at ( 0,   -4.2) {$\mathbf{M}^{-1}\mathbf{M}_{\text{face}}$};
      \node[ew] (pl) at (-2.0, -4.2) {$+$};
      \node[ew] (pr) at ( 2.0, -4.2) {$+$};
      \node[inp] (ol) at (-2.0, -5.6) {$\partial_t\mathbf{v}$};
      \node[inp] (or) at ( 2.0, -5.6) {$\partial_t u$};

      \foreach \a/\b in {u/G, v/D, u/g, v/g, g/F, F/FM,
        G/pl, D/pr, FM/pl, FM/pr, pl/ol, pr/or}
      {\draw[arr,->] (\a) -- (\b);}

      \node[buf] (bl) at (-2.0, -2.75) {};
      \node[buf] (br) at ( 2.0, -2.75) {};

      \badge{(-1.2, -1.9)}{\stgDB}
      \badge{( 2.8, -1.9)}{\stgDB}
      \badge{( 2.8, -5.05)}{\stgDB}

      \badge{($(G.north west)+(0pt,1pt)$)}{\stgRewrite}
      \badge{($(D.north west)+(0pt,1pt)$)}{\stgRewrite}
      \badge{($(FM.north west)+(0pt,1pt)$)}{\stgRewrite}
      \badge{($(g.south west)+(0pt,-1pt)$)}{\stgIdx}
      \badge{($(bl.west)+(-6pt,0)$)}{\stgMat}
      \badge{($(br.east)+(6pt,0)$)}{\stgMat}
      \badge{($(G.south east)+(0pt,-1pt)$)}{\stgFuse}
      \badge{($(D.south east)+(0pt,-1pt)$)}{\stgFuse}
      \badge{($(FM.south east)+(0pt,-1pt)$)}{\stgFuse}
    \end{scope}

    \begin{scope}[yshift=-6.55cm, xshift=-2.0cm]
      \node[inp, minimum size=3.2mm] at (0, 0) {};
      \node[key] at (0.22, 0) {input/output};
      \node[ew, minimum size=3.2mm] at (2.25, 0) {};
      \node[key] at (2.47, 0) {elementwise};
      \node[es, minimum height=3mm, minimum width=4.5mm, inner sep=0pt]
      at (4.5, 0) {};
      \node[key] at (4.78, 0) {einsum};
      \node[ga, minimum height=3mm, minimum width=4.5mm, inner sep=0pt]
      at (6.2, 0) {};
      \node[key] at (6.48, 0) {gather};
      \draw[kern, rounded corners=1.5pt] (7.65, -0.15) rectangle (8.15, 0.15);
      \node[key] at (8.2, 0) {GPU kernel};
      \node[buf] at (10.3, 0) {};
      \node[key] at (10.42, 0) {temporary};
    \end{scope}
  \end{tikzpicture}
  \caption{Lowering pipeline for a representative right-hand side of a first-order
    wave equation. Some nodes, such as scalar scaling and boundary handling, are
    omitted for simplicity.
    Here, $\mathbf{G}$ and $\mathbf{D}$ denote local gradient and divergence
    evaluation, respectively, and $\mathbf{M}_{\text{face}}$ and
    $\mathbf{M}^{-1}$ denote face mass and inverse mass matrix application,
    respectively. The symbol $\mathcal{F}$ is shorthand for the collection of
    array operations used to evaluate the numerical flux.
    (a)~Computation graph traced from the array operations in our DG-FEM solver.
    (b)~Our pipeline produces three kernels in five stages:
    \stagenum{\stgRewrite}~term rewriting fuses the inverse mass operator with
    the derivative and face-mass einsums,
    \stagenum{\stgMat}~a materialization policy stores as few temporaries as possible
    while evaluating at most one einsum in each stored expression,
    \stagenum{\stgIdx}~indirection fusion composes successive gathers into one,
    \stagenum{\stgFuse}~kernel fusion places einsums with the same index
    expression in one kernel, making each kernel a batched einsum that shares
    its reference-element matrices, and
    \stagenum{\stgDB}~\textsc{Feinsum}~\cite{kulkarni2026feinsum} supplies a
    tuned loop nest for each batched einsum.}
  \label{fig:intro_pipeline}
\end{figure}
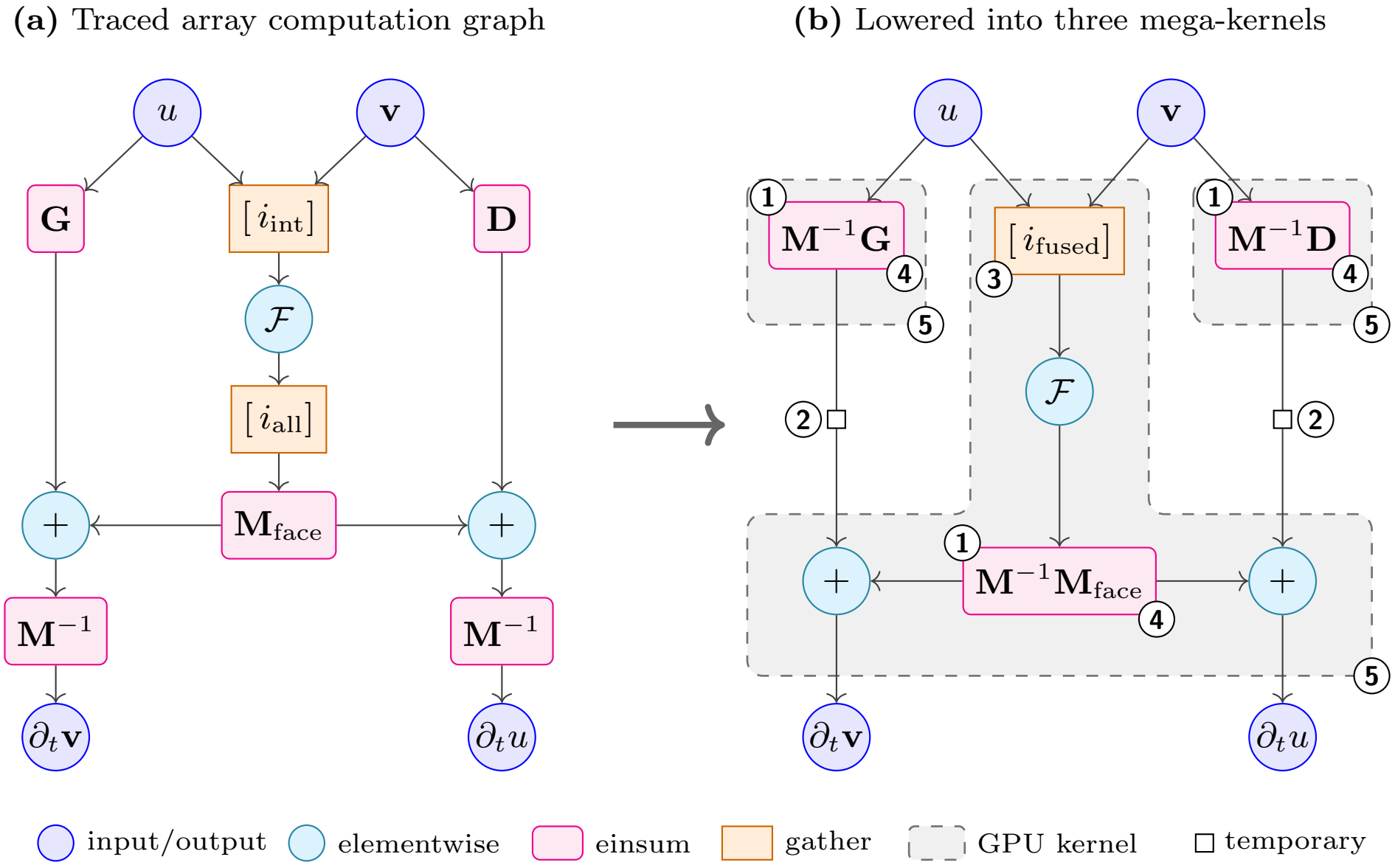

Our method performs significantly better than general-purpose $n$-d array
programming systems and provides performance comparable to that of
state-of-the-art DG-FEM implementations. Importantly, our approach remains
agnostic to the user's choice of function space or the specific equation being
solved, making it applicable and adaptable to most array expression graphs
encountered within the context of a DG-FEM operator. Our system separates
numerical modeling concerns from high-performance concerns. This may free
experts in numerical modeling from having to consider details of a specific GPU
being targeted.

In particular, we present the following contributions:
\begin{itemize}
  \item An indexing fusion pass for DG-FEM array computation graphs that
    replaces nested indirect access, $\left(\left(A[i_1]\right)[i_2]
    \ldots\right)[i_n]$, with a single gather,
    $A[i_{1,2,\ldots,n}^{\text{fused}}]$. The pass eliminates the potential for intermediate
    DOF vector materializations and their associated global-memory traffic while
    preserving array-indexing semantics.

  \item A Z3-based~\cite{leonardo2008z3}, einsum-aware materialization algorithm
    for DG-FEM array computation graphs. Given a graph, the algorithm minimizes
    the number of materialized nodes subject to the constraint that every
    materialized node contains at most one einsum. This prevents one einsum from
    being inlined into another while permitting fusion with surrounding
    elementwise operations.

  \item A batched einsum kernel-fusion algorithm that extends Kennedy et
    al.'s~\cite{kennedy1994maximizing} loop-fusion algorithm to evaluate einsum
    nodes with identical index notation in the same kernel. This enables reuse
    of common data across local operator evaluations while preserving the
    batched einsum structure required to leverage \textsc{Feinsum}'s database of
    loop-transformation and work-partitioning strategies.

  \item A DG-FEM solver based on the $n$-dimensional array-programming paradigm
    that leverages the above-mentioned DG-FEM-specific transformation strategy.
    Within the solver, DG-FEM constructs, such as local derivatives and fluxes,
    all operate on $n$-dimensional arrays. This representation permits
    composition with user-specified operations without explicit low-level
    programming. Across the evaluated workloads, the generated implementation
    achieves performance competitive with the hand-tuned \textsc{libParanumal}
    implementation.
\end{itemize}

The techniques described here have been deployed and used within a predictive
science research center~\cite{diener2025mirge} funded by the Department of
Energy (DOE), with the goal of attaining a predictive capability for supersonic
combusting ramjet (scramjet) engines.

\section{Background}\label{sec:background}
\subsection{Expressing DG-FEM Numerics as Array
Programs}\label{sec:background_dgfem}
We briefly review the discontinuous Galerkin finite element method
(DG-FEM) in sufficient depth to describe the computational workload addressed by
our optimization passes in Section~\ref{sec:algorithm}. Readers seeking a fuller
treatment may consult Hesthaven et al.~\cite{hesthaven2007nodal}.
To illustrate the numerical structure of a DG-FEM application, we consider
the wave equation in first-order conservation law form:
\begin{equation}
  \label{eq:wave_eqn_bulk}
  \begin{aligned}
    \partial_t u          &= c \nabla \cdot \mathbf{v}, \\
    \partial_t \mathbf{v} &= c \nabla u,
  \end{aligned}
\end{equation}
with constant wave speed $c>0$, posed on a domain $\Omega \subset \mathbb{R}^3$.
We partition the domain into $N_e$ face-conforming tetrahedra $D_e$ with
pairwise-disjoint interiors, so that $\Omega = \bigcup_{e=1}^{N_e} {D}_e$. For
simplicity, we use an affine geometry mapping
$\boldsymbol{\xi}\mapsto\mathbf{x}$ from a reference tetrahedron $\hat{D}$ to
each $D_e$. On the boundary we impose the homogeneous Dirichlet condition
\begin{equation}\label{eq:wave_eqn_bc}
  u(\mathbf{x}, t)\bigr|_{\partial \Omega} = 0.
\end{equation}

On each element, we represent the approximate solution in a nodal basis,
\begin{equation}
  \label{eq:wave_eqn_nodal_interp}
  u_h|_{D_e}(\mathbf{x}, t) = \sum_{j=1}^{N_p} \hat{u}[e,j](t)\,
  \phi_j^e(\mathbf{x}),
  \qquad
  v_{h,d}|_{D_e}(\mathbf{x}, t) = \sum_{j=1}^{N_p} \hat{v}[d,e,j](t)\,
  \phi_j^e(\mathbf{x}),
\end{equation}
where $d\in\{1,2,3\}$ indexes the spatial dimensions of $\mathbf{v}_h$ and
$\phi^e_j$ is the degree-$p$ Lagrange polynomial on $D_e$ associated with the
$j$-th node $\mathbf{x}_j^e$, so that $\hat{u}[e,j](t) = u_h(\mathbf{x}_j^e,t)$.
We represent the nodal coefficients as arrays: $\hat{u}$ of shape $(N_e, N_p)$
and $\hat{v}$ of shape $(3, N_e, N_p)$. The degree $p$ determines the number of
nodes per element, $N_p=(p+1)(p+2)(p+3)/6$, and the number of nodes per face,
$N_{fp}=(p+1)(p+2)/2$; each tetrahedron has $N_f=4$ faces.

Substituting~\eqref{eq:wave_eqn_nodal_interp} into a cell-wise weak
formulation of~\eqref{eq:wave_eqn_bulk}, integrating by parts once, and
introducing a numerical flux yields the semidiscrete DG-FEM system
\begin{equation}\label{eq:wave_dgfem_discr}
  \begin{aligned}
    \frac{\mathrm{d}\hat{u}}{\mathrm{d}t} &= \mathbf{M}^{-1}\Bigl(
      -c\,\mathbf{D}(\hat{v})
    + \mathbf{M}_{\text{face}}\bigl(\hat{f}^{*}_{u}\bigr)\Bigr), \\
    \frac{\mathrm{d}\hat{v}[d]}{\mathrm{d}t} &= \mathbf{M}^{-1}\Bigl(
      -c\,\mathbf{G}(\hat{u})[d]
    + \mathbf{M}_{\text{face}}\bigl(\hat{f}^{*}_{v}[d]\bigr)\Bigr),
    \qquad d\in\{1,2,3\}.
  \end{aligned}
\end{equation}
The operators in~\eqref{eq:wave_dgfem_discr} act on generic arrays $w$ of
the indicated shapes as follows.
\begin{itemize}
  \item \emph{Weak divergence and weak gradient.} For $w$ of shape $(3,N_e,N_p)$
    and $(N_e,N_p)$, respectively,
    \begin{align}
      \label{eq:define_local_weak_divergence}
      \mathbf{D}(w)[e,i] &=
      \sum_{d=1}^{3}\sum_{r=1}^{3}\sum_{j=1}^{N_p}
      \mathcal{J}[d,r,e]\,\mathcal{S}[r,i,j]\,w[d,e,j], \\
      \label{eq:define_local_weak_gradient}
      \mathbf{G}(w)[d,e,i] &=
      \sum_{r=1}^{3}\sum_{j=1}^{N_p}
      \mathcal{J}[d,r,e]\,\mathcal{S}[r,i,j]\,w[e,j].
    \end{align}
    Here, $\mathcal{J}[d,r,e] = \lvert\det(\partial\mathbf{x}/
    \partial\boldsymbol{\xi})\rvert\,\partial\xi_r/\partial x_d$, evaluated on
    $D_e$, collects the metric terms, and $\mathcal{S}[r,i,j]$ is the reference
    weak-derivative matrix along the $r$-th reference axis.

  \item \emph{Face mass matrix.} For $w$ of shape $(N_f,N_e,N_{fp})$,
    \[
      \mathbf{M}_{\text{face}}(w)[e,i] =
      \sum_{f=1}^{N_f}\sum_{j=1}^{N_{fp}}
      \mathcal{J}_{\text{surf}}[f,e]\,\mathcal{M}_{\text{face}}[i,f,j]\,w[f,e,j],
    \]
    where $\mathcal{J}_{\text{surf}}[f,e]$ is the surface Jacobian of face $f$
    of $D_e$ and $\mathcal{M}_{\text{face}}[i,f,j]$ is the reference face mass
    matrix for the face $f$.

  \item \emph{Inverse mass matrix.} For $w$ of shape $(N_e,N_p)$,
    \[
      \mathbf{M}^{-1}(w)[e,i] =
      \sum_{j=1}^{N_p}\mathcal{J}_{\text{inv}}[e]\,\mathcal{M}_{\text{inv}}[i,j]
      \,w[e,j],
    \]
    where $\mathcal{M}_{\text{inv}}$ is the inverse of the reference mass
    matrix and $\mathcal{J}_{\text{inv}}[e] =
    1/\lvert\det(\partial\mathbf{x}/\partial\boldsymbol{\xi})\rvert$ on $D_e$
    is the reciprocal of the Jacobian determinant.

  \item \emph{Traces.} The face terms act on traces, i.e., nodal values
    restricted to element faces. The interior and exterior traces correspond
    to the following gather operations:
    \begin{align*}
      \hat{u}^{+}[f,e,j] = \hat{u}\left[e,\pi^{+}_{\text{node}}[f,e,j]\right],\\
      \hat{u}^{-}[f,e,j] =
      \hat{u}\left[\pi^{-}_{\text{el}}[f,e],\pi^{-}_{\text{node}}[f,e,j]\right].
    \end{align*}
    Here, $\pi_{\text{node}}^{\pm}[f,e,j]$ specify the local volume-node indices
    for the interior ($+$) and exterior ($-$) traces at node $j$ of face $f$ of
    element $e$. The interior trace reads from element $e$ itself. On an
    interior face, $\pi_{\text{el}}^{-}[f,e]$ maps to the neighboring element
    sharing the face $f$. The node mappings select the corresponding volume
    nodes on the two sides of the face, accounting for their relative
    orientation.

    Since $\pi^{-}_{\text{el}}$ and $\pi^{\pm}_{\text{node}}$ are integer-valued
    mappings, they can be represented as integer arrays, and consequently, the
    traces are obtained via \textsc{NumPy}-style advanced-indexing operations.
    In practice, the exterior trace is assembled from a chain of such gathers:
    volume nodes onto interior faces, followed by interior and boundary faces
    onto all faces.

  \item \emph{Numerical flux.} With $\hat{q}^{\pm} = (\hat{u}^{\pm},
    \hat{v}^{\pm})$ and the outward unit normal $\mathbf{n}[d,f,e]$, the flux
    terms are evaluated pointwise at each face node:
    \[
      \bigl(\hat{f}^{*}_{u},\, \hat{f}^{*}_{v}\bigr)
      = \mathcal{F}\bigl(\hat{q}^{+}, \hat{q}^{-}, \mathbf{n}\bigr).
    \]
    For example, the central flux is $\hat{f}^{*}_{u} = \tfrac{c}{2}
    \sum_{d}\mathbf{n}[d]\,(\hat{v}^{+}[d]+\hat{v}^{-}[d])$ and
    $\hat{f}^{*}_{v}[d] =
    \tfrac{c}{2}\,\mathbf{n}[d]\,(\hat{u}^{+}+\hat{u}^{-})$.
\end{itemize}

Evaluating~\eqref{eq:wave_dgfem_discr} therefore involves gathers that form the
traces, the numerical flux, and einsums for $\mathbf{D}$, $\mathbf{G}$,
$\mathbf{M}_{\text{face}}$, and $\mathbf{M}^{-1}$. These map directly to
\textsc{NumPy}-style advanced indexing, elementwise arithmetic, and einsum
expressions, respectively.

\subsection{Einstein Summation (``einsum'')}\label{sec:background_einsum}
We use \emph{Einstein summation} to denote multidimensional
array contractions, represented using the notation supported by
\textsc{NumPy}~\cite{harris2020array,kulkarni2026feinsum}.
We represent an einsum expression by the tuple
$\bigl(n, \mathcal{I}^{\mathrm{out}}, (\mathcal{A}^k)_{k=1}^{n},
(\mathcal{I}^{\mathrm{in}, k})_{k=1}^{n}\bigr)$, where $n$ is the number of
input arrays, $\mathcal{I}^{\mathrm{out}}$ is the output index list,
$(\mathcal{A}^k)_{k=1}^{n}$ is the sequence of input arrays, and
$(\mathcal{I}^{\mathrm{in}, k})_{k=1}^{n}$ is the sequence of corresponding
input index lists. We sometimes omit $n$ when it is clear from context.
For example, $\bigl((i,j), (A,B), ((i,k),(k,j))\bigr)$ with
$A\in\mathbb{R}^{10\times4}$ and $B\in\mathbb{R}^{4\times10}$ denotes the
matrix product $R[i,j]=\sum_{k=0}^{3}A[i,k]\,B[k,j]$.

A \emph{batched einsum}~\cite[Section~4]{kulkarni2026feinsum} is a collection of
$b$ einsums that share $n$, $\mathcal{I}^{\mathrm{out}}$, and
$(\mathcal{I}^{\mathrm{in},k})_{k=1}^{n}$, but have distinct operand sequences.

\subsection{Term Rewriting}\label{sec:background_rewriting}
We express our transformations of array expressions as rewrite rules, using the
notation of~\cite[Section~2.1]{baader1998termrewriting}.

\begin{definition}[Rewrite rule and rule set]
  A \emph{rewrite rule} $\rho : l \to r$ is an ordered pair of terms.
  The rule $\rho$ applies to a term $s$ at position $p$ if $s|_p = l\sigma$ for
  some substitution $\sigma$ of pattern variables; the result is
  $s \xrightarrow[\rho,p]{} s[r\sigma]_p$.
  For a set of rules $\mathcal{R}$ we write $s \xrightarrow[\mathcal{R}]{} t$ if
  $s \xrightarrow[\rho,p]{} t$ for some $\rho\in\mathcal{R}$ and
  position $p$, and
  $s \xrightarrow[\mathcal{R}]{*} t$ for its reflexive-transitive closure.
\end{definition}

\section{System Overview}\label{sec:system_overview}
Figure~\ref{fig:system_overview} shows the lowering pipeline of our system.
The user writes a DG-FEM solver in \textsc{Python} using $n$-dimensional array
operations. These operations are traced into an \emph{array expression graph},
which captures the algebraic structure of the computation. The graph is then
rewritten into a \emph{scalar IR}, which makes loops, statements, and memory buffers
explicit, and is finally passed to code generation to produce GPU kernels. Our
DG-FEM-specific transformations act on the two IRs: $\tau_1$ on the array
expression graph and $\tau_2$ on the scalar IR. The remainder of this section
describes each stage of the pipeline.


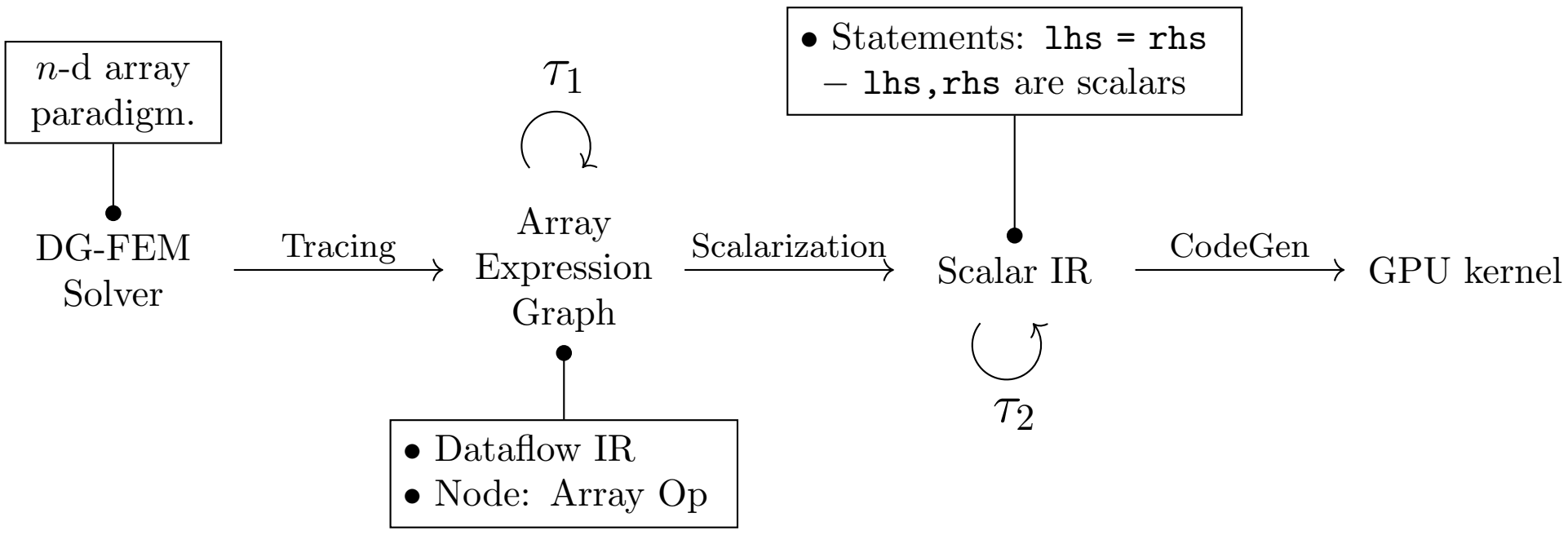
\begin{figure}[h]
  \centering
  \begin{tikzpicture}[scale=0.87, transform shape]
    \node[align=center, text width=2cm] (solver) at (0, 0) {DG-FEM Solver};
    \node[align=center, text width=2cm] (pytato) at (4.2, 0)
    {Array Expression Graph};
    \node[align=center, text width=2cm] (loopy) at (8.4, 0) {Scalar IR};
    \node[align=center, text width=2cm] (opencl) at (12.6, 0) {GPU kernel};

    \draw[->] (solver.east) --
    node[midway, above, text depth=0pt, font=\small] {Tracing}
    (pytato.west);
    \draw[->] (pytato.east) --
    node[midway, above, text depth=0pt, font=\small]
    {Scalarization}
    (loopy.west);
    \draw[->] (loopy.east) --
    node[midway, above, text depth=0pt, font=\small] {CodeGen}
    (opencl.west);

    \node[draw, align=center, text width=1.8cm, inner sep=3pt]
    (array-paradigm) at ([yshift=1.2cm]solver.north)
    {$n$-d array paradigm.};
    \draw[{Circle}-] (solver.north) -- (array-paradigm.south);

    \node[draw, align=left, text width=3cm, minimum height=1cm]
    (dataflow-ir) at ([yshift=-1.2cm]pytato.south) {
      $\bullet$ Dataflow IR\\
    $\bullet$ Node: Array Op};
    \draw[{Circle}-] (pytato.south) -- (dataflow-ir.north);
    \coordinate (tau-one-center) at ([yshift=.65cm]pytato.north);
    \draw[->] ([xshift=-.32cm, yshift=-.4cm]tau-one-center)
    arc[start angle=220, end angle=-40, radius=.32cm];
    \node[font=\Large] (tau-one) at ([yshift=.45cm]tau-one-center)
    {$\tau_1$};

    \node[draw, align=left, text width=4cm, minimum height=1cm]
    (loopy-ir) at ([yshift=1.7cm]loopy.north) {
      $\bullet$ Statements: \texttt{lhs = rhs}\\
    $\;\;-$ \texttt{lhs,rhs} are scalars};
    \draw[{Circle}-] (loopy.north) -- (loopy-ir.south);
    \coordinate (tau-two-center) at ([yshift=-.65cm]loopy.south);
    \draw[->] ([xshift=-.32cm, yshift=.4cm]tau-two-center)
    arc[start angle=-220, end angle=40, radius=.32cm];
    \node[font=\Large] (tau-two) at ([yshift=-.45cm]tau-two-center)
    {$\tau_2$};
  \end{tikzpicture}
  \caption{Lowering pipeline of the proposed system. The transformations
    $\tau_1$ and $\tau_2$ operate on the array expression graph and scalar IR,
  respectively, and constitute the primary contributions of this work.}
  \label{fig:system_overview}
\end{figure}


\paragraph{DG-FEM solver}
In our system, the computational scientist expresses the numerical scheme of
their solver in terms of DG-FEM primitives, such as local derivatives and
lifting terms, provided by the Python package
\textsc{grudge}.\footnote{\textsc{grudge} is open source and available at
\url{https://github.com/inducer/grudge}.} \textsc{grudge} represents all
numerical data, including DOF vectors and geometric terms, as $n$-dimensional
arrays, and it delegates every array operation to a user-selected backend that
we call an \emph{array context}. The array context determines the concrete
array type: with a \textsc{NumPy}-based array context, for instance, all data
are stored as \texttt{numpy.ndarray} objects, whereas with a
\textsc{CuPy}-based array context they are stored as \texttt{cupy.ndarray}
objects.

With this abstraction, the scientist can implement the solver once and then
execute it on either the CPU or the GPU, with either eager or lazy evaluation,
simply by switching the array context.

\paragraph{Tracing}
We use the array context abstraction to plug in our array programming system
tuned for DG-FEM workloads. Our array system is based on lazy evaluation, which,
rather than computing results eagerly, builds an array expression graph for
every operation. It is implemented as a Python library, called
\textsc{Pytato}.\footnote{\textsc{Pytato} is open source and available at
\url{https://github.com/inducer/pytato}.} Listing~\ref{lst:sample-pytato-code}
shows a small \textsc{Pytato} program, and Figure~\ref{fig:pytato-sample-ir}
shows the graph traced from it.
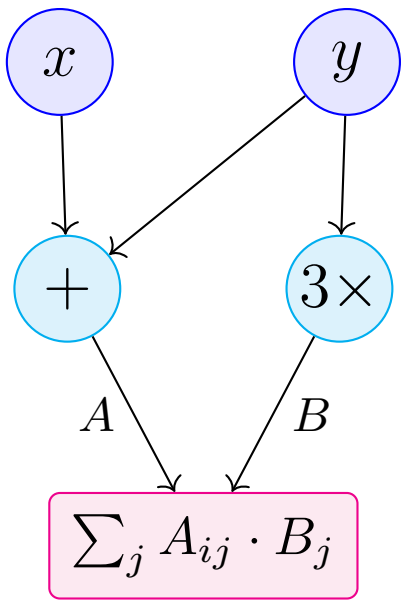
\begin{figure}[ht]
  \centering
  \begin{minipage}[b]{0.59\linewidth}
    \begin{lstlisting}[style=pythonstyle, frame=lines, numbers=left, caption={\textsc{Pytato}
    code computing a 10-long array $\left(\text{out}\right)_i = \sum_{j}
    \left(x_{ij}+y_j\right) \cdot \left(3y_j\right)$, where
    $x$ is a $10\times4$ input array and $y$ is a $4$-long input array,
    both containing double-precision floating-point values.},
    label={lst:sample-pytato-code}]
import pytato as pt

x = pt.make_placeholder("x", shape=(10,4))
y = pt.make_placeholder("y", shape=4)

out = pt.einsum("ij,j(*@\color{codepurple}$\rightarrow$@*)i", x+y, 3*y)\end{lstlisting}
  \end{minipage}\hfill
  \begin{minipage}[b]{0.38\linewidth}
    \centering
    \begin{tikzpicture}[
        input/.style={circle, draw=blue, fill=blue!10,
          minimum size=7mm,
        font=\large},
        operation/.style={circle, draw=cyan, fill=cyan!12,
        minimum size=7mm, inner sep=0pt, font=\large},
        einsum/.style={draw=magenta, fill=magenta!10, rounded corners=2pt,
        inner sep=4pt, align=center}
      ]
      \node[input] (x) at (-.95, 0) {$x$};
      \node[input] (y) at (.95, 0) {$y$};
      \node[operation] (add) at (-0.9, -1.5) {$+$};
      \node[operation] (scale) at (0.9, -1.5) {$3\times$};
      \node[einsum] (einsum) at (0, -3.2)
      {$\sum_{j} A_{ij}\cdot B_j$};

      \draw[->] (x) -- (add);
      \draw[->] (y) -- (add);
      \draw[->] (y) -- (scale);
      \draw[->] (add) -- (einsum)
      node[midway, left, font=\small] {$A$};
      \draw[->] (scale) -- (einsum)
      node[midway, right, font=\small] {$B$};
    \end{tikzpicture}
    \captionof{figure}{Intermediate Representation traced from
    Listing~\ref{lst:sample-pytato-code}.}\label{fig:pytato-sample-ir}
  \end{minipage}
\end{figure}
\paragraph{Array expression graph}
Each node of the graph represents an $n$-dimensional array. A node consists of
an operation type and a list of predecessor nodes that supply the operation's
inputs. In Figure~\ref{fig:pytato-sample-ir}, for example, the $+$ node has two
predecessors and the $3\times$ node has one. Operation types have the
granularity of \textsc{NumPy} operations, such as indexing, reshaping,
elementwise arithmetic, and einsums, and each node's shape and data type follow
from its operation type. The graph has no control flow: every node is evaluated
unconditionally, and predicated element-wise evaluation is expressed through a
ternary-like operation type. The graph is therefore acyclic, and the only
constraint on evaluation order is that each node be evaluated after its
predecessors. This design draws on concepts from graph-based IRs such as Click
et al.'s \textit{Sea of Nodes}~\cite{click1995seaofnodes} and the XLA
IR~\cite{frostig2018compiling}.

\paragraph{Scalar IR and code generation}
Scalarization lowers the array expression graph to a scalar IR, implemented with
\textsc{Loopy}~\cite{klockner2014loo,klocknerloopyfem}, from which GPU kernel
code is generated. A scalar-IR program consists of statements nested in loops
whose left-hand sides are scalar expressions over array elements, and whose
right-hand sides are variable or array element references.
Scalarization is governed by a \emph{materialization policy}, which selects the
nodes in the expression graph that must be stored in buffers. Input arrays
already reside in buffers, and output nodes are always materialized because
their values are returned to the caller. Each materialized node becomes one
statement in its own loop nest, while each unmaterialized node is inlined into
the statements that use it. Materializing an intermediate node requires
allocating a temporary buffer and writing it to and reading it back from global
memory, whereas inlining it recomputes its value at every use.

\paragraph{DG-FEM specific transformations}
Our novel contributions are the chains of transformations $\tau_1$ and $\tau_2$ in
Figure~\ref{fig:system_overview}, described in Section~\ref{sec:algorithm}.
$\tau_1$ rewrites the array expression graph and selects its materialization
policy, and, $\tau_2$ fuses and optimizes the loop nests of the scalar IR.
Although we implement them in \textsc{Pytato} and \textsc{Loopy}, the
transformations rely only on the two levels of abstraction described above and
could be realized in other frameworks, such as MLIR~\cite{lattner2020mlir} and
XLA~\cite{frostig2018compiling}.

\section{Algorithm}\label{sec:algorithm}
The compilation pipeline in Figure~\ref{fig:system_overview} applies
transformations at two levels of abstraction. The array expression graph
captures the algebraic structure of the workload, whereas the scalar IR
represents lower-level details, including loop scheduling and data movement
through the memory hierarchy. We first apply three transformations to the
array expression graph traced from the DG-FEM solver, as described in
Sections~\ref{sec:algorithm:algebraic_rewrites}--\ref{sec:algorithm:indirection_fusion}.
The resulting graph is then lowered to the scalar IR, where we apply the
transformations described in
Sections~\ref{sec:algorithm:batched_einsum_fusion}
and~\ref{sec:algorithm:database_retrieval}.

\subsection{Fusing Inverse Mass with Face-Mass and Local Derivative
Operations}\label{sec:algorithm:algebraic_rewrites}
Equation~\eqref{eq:wave_dgfem_discr} shows the high-level structure of a DG-FEM
array program. Our materialization policy, described in
Section~\ref{sec:algorithm:materialization_policy}, does not allow one einsum to
be inlined into another. As a result, evaluating~\eqref{eq:wave_dgfem_discr}
without any transformations would allocate a temporary buffer for the operand of
each inverse mass operation. We apply a series of three rewrites to replace
these chained einsums with single einsums. For the $x$-component of
$\mathrm{d}\hat{v}/\mathrm{d}t$, the rewrites proceed as follows:
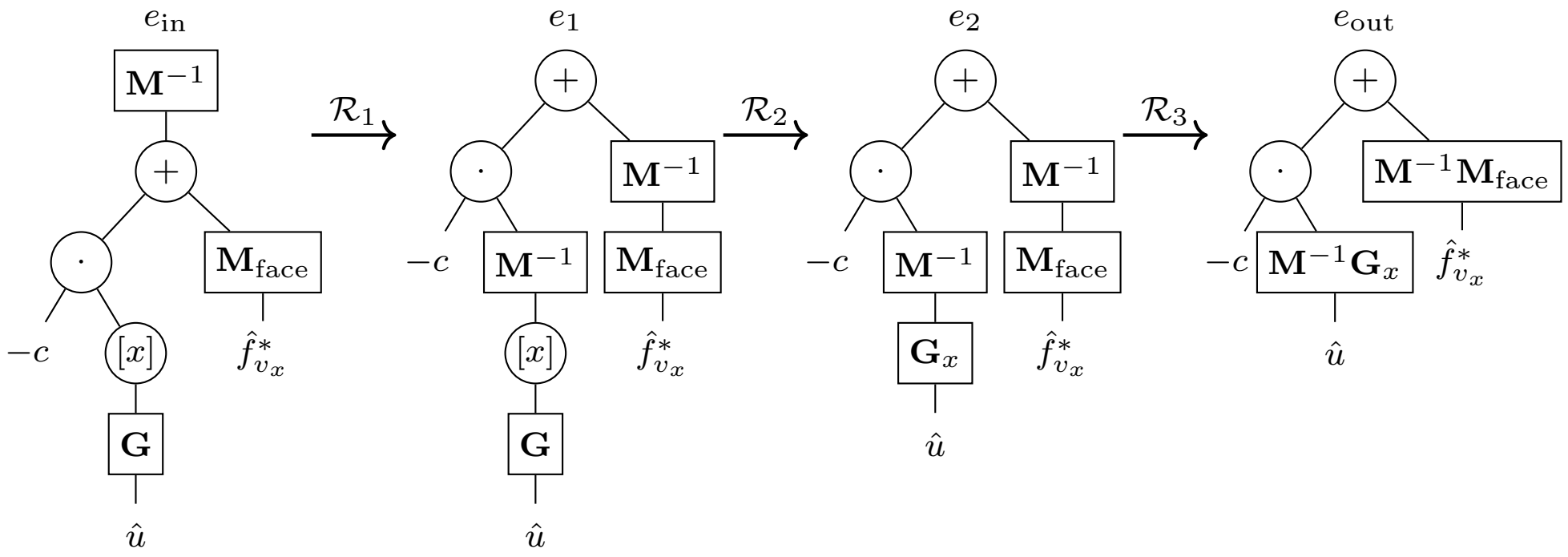
\begin{center}
  \begin{tikzpicture}[
      every node/.style={font=\footnotesize, inner sep=2pt},
      op/.style={draw, circle, inner sep=0pt, minimum size=5mm},
      es/.style={draw, rectangle, inner xsep=2.5pt, minimum height=5mm},
      leaf/.style={minimum height=5mm},
      ln/.style={draw, line width=0.4pt},
      rw/.style={draw, ->, line width=0.8pt},
      ptitle/.style={font=\footnotesize, anchor=base},
    ]
    \path (0, 1.0); 
    \begin{scope}
      \node[ptitle] at (0, 0.45) {$e_{\text{in}}$};
      \node[es]   (m)  at (0, 0)        {$\mathbf{M}^{-1}$};
      \node[op]   (p)  at (0, -0.75)     {$+$};
      \node[op]   (t)  at (-0.7, -1.50)  {$\cdot$};
      \node[es]   (f)  at (0.8, -1.50)   {$\mathbf{M}_{\text{face}}$};
      \node[leaf] (c)  at (-1.15, -2.25)  {$-c$};
      \node[op]   (i)  at (-0.25, -2.25)  {$[x]$};
      \node[leaf] (fl) at (0.8, -2.25)   {$\hat{f}^{*}_{v_x}$};
      \node[es]   (g)  at (-0.25, -3.00)  {$\mathbf{G}$};
      \node[leaf] (u)  at (-0.25, -3.75)  {$\hat{u}$};
      \foreach \a/\b in {m/p, p/t, p/f, t/c, t/i, f/fl, i/g, g/u}
      {\draw[ln] (\a) -- (\b);}
    \end{scope}
    \draw[rw] (1.2, -0.45) -- node[above] {$\mathcal{R}_1$} (1.9, -0.45);

    \begin{scope}[xshift=3.3cm]
      \node[ptitle] at (0, 0.45) {$e_1$};
      \node[op]   (p)  at (0, 0)        {$+$};
      \node[op]   (t)  at (-0.7, -0.75)  {$\cdot$};
      \node[es]   (mf) at (0.8, -0.75)   {$\mathbf{M}^{-1}$};
      \node[leaf] (c)  at (-1.15, -1.50)  {$-c$};
      \node[es]   (mg) at (-0.25, -1.50)  {$\mathbf{M}^{-1}$};
      \node[es]   (f)  at (0.8, -1.50)   {$\mathbf{M}_{\text{face}}$};
      \node[op]   (i)  at (-0.25, -2.25)  {$[x]$};
      \node[leaf] (fl) at (0.8, -2.25)   {$\hat{f}^{*}_{v_x}$};
      \node[es]   (g)  at (-0.25, -3.00)  {$\mathbf{G}$};
      \node[leaf] (u)  at (-0.25, -3.75)  {$\hat{u}$};
      \foreach \a/\b in {p/t, p/mf, t/c, t/mg, mf/f, f/fl, mg/i, i/g, g/u}
      {\draw[ln] (\a) -- (\b);}
    \end{scope}
    \draw[rw] (4.6, -0.45) -- node[above] {$\mathcal{R}_2$} (5.3, -0.45);

    \begin{scope}[xshift=6.6cm]
      \node[ptitle] at (0, 0.45) {$e_2$};
      \node[op]   (p)  at (0, 0)        {$+$};
      \node[op]   (t)  at (-0.7, -0.75)  {$\cdot$};
      \node[es]   (mf) at (0.8, -0.75)   {$\mathbf{M}^{-1}$};
      \node[leaf] (c)  at (-1.15, -1.50)  {$-c$};
      \node[es]   (mg) at (-0.25, -1.50)  {$\mathbf{M}^{-1}$};
      \node[es]   (f)  at (0.8, -1.50)   {$\mathbf{M}_{\text{face}}$};
      \node[leaf] (fl) at (0.8, -2.25)   {$\hat{f}^{*}_{v_x}$};
      \node[es]   (g)  at (-0.25, -2.25)  {$\mathbf{G}_x$};
      \node[leaf] (u)  at (-0.25, -3.00)  {$\hat{u}$};
      \foreach \a/\b in {p/t, p/mf, t/c, t/mg, mf/f, f/fl, mg/g, g/u}
      {\draw[ln] (\a) -- (\b);}
    \end{scope}
    \draw[rw] (7.9, -0.45) -- node[above] {$\mathcal{R}_3$} (8.6, -0.45);

    \begin{scope}[xshift=9.9cm]
      \node[ptitle] at (0, 0.45) {$e_{\text{out}}$};
      \node[op]   (p)  at (0, 0)        {$+$};
      \node[op]   (t)  at (-0.7, -0.75)  {$\cdot$};
      \node[es]   (f)  at (0.8, -0.75)
      {$\mathbf{M}^{-1}\mathbf{M}_{\text{face}}$};
      \node[leaf] (c)  at (-1.15, -1.50)  {$-c$};
      \node[es]   (g)  at (-0.25, -1.50)  {$\mathbf{M}^{-1}\mathbf{G}_x$};
      \node[leaf] (fl) at (0.8, -1.50)  {$\hat{f}^{*}_{v_x}$};
      \node[leaf] (u)  at (-0.25, -2.25)  {$\hat{u}$};
      \foreach \a/\b in {p/t, p/f, t/c, t/g, f/fl, g/u}
      {\draw[ln] (\a) -- (\b);}
    \end{scope}
  \end{tikzpicture}
\end{center}

\noindent where boxes denote einsums, $[x]$ selects the $x$-component of the
gradient, and $\mathbf{G}_x$ computes only that component. First,
$\mathcal{R}_1$ distributes the inverse mass over the sum. Next, $\mathcal{R}_2$
moves the indexing into the gradient, so that the inverse mass acts directly on
$\mathbf{G}_x$. Finally, $\mathcal{R}_3$ fuses each inverse mass with the einsum
it acts on. The resulting subexpression, $e_{\mathrm{out}}$, has no chained
einsums, and therefore no longer needs a temporary buffer for the operand of the
inverse mass, thereby reducing the memory footprint during execution.

Each of $\mathcal{R}_1$, $\mathcal{R}_2$, and $\mathcal{R}_3$ is a set of rewrite
rules, applied exhaustively before the next. The rest of this section defines
them in turn, using the notation of Section~\ref{sec:background_rewriting}.

\paragraph{\texorpdfstring{$\mathcal{R}_1$}{R1}: Distributing the inverse mass}
The rule set $\mathcal{R}_{1} = \{\mathsf{DistAdd}, \mathsf{DistScale}\}$
applies the distributive law to the einsum representing the inverse mass
operator. Its two rules move the inverse mass past additions and scalar
multiplications, respectively:
\begin{align*}
  \mathsf{DistAdd}\colon\quad
  & \operatorname{einsum}\!\left(
    (e,i), ((e),(i,k),(e,k)); J, D,
    \colorbox{blue!15}{$u + v$}\right)
  \\
  & \;\;\longrightarrow
  \operatorname{einsum}\!\left(
    (e,i), ((e),(i,k),(e,k)); J, D,
    \colorbox{blue!15}{$u$}\right)
  \\
  & \qquad\;\;{}+
  \operatorname{einsum}\!\left(
    (e,i), ((e),(i,k),(e,k)); J, D,
    \colorbox{blue!15}{$v$}\right)
  \\
  & \qquad \text{if } \text{\sc Shape}(u)=\text{\sc Shape}(v)
  \\[1.25ex]
  \mathsf{DistScale}\colon\quad
  & \operatorname{einsum}\!\left(
    (e,i), ((e),(i,k),(e,k)); J, D,
    \colorbox{blue!15}{$\kappa \cdot u$}\right)
  \\
  & \;\;\longrightarrow
  \colorbox{blue!15}{$\kappa$} \cdot
  \operatorname{einsum}\!\left(
    (e,i), ((e),(i,k),(e,k)); J, D,
    \colorbox{blue!15}{$u$}\right),
\end{align*}
where $J$, $D$, $u$ and $v$ are pattern variables denoting multidimensional
arrays, and $\kappa$ is a pattern variable denoting a zero-dimensional array or
a scalar literal. The einsum's indices, $e$, $i$, and $k$, are also pattern
variables, which match distinct indices of an einsum regardless of their names
in the traced program. $\operatorname{einsum}$ is the opcode for einsum, and $+$
and $\cdot$ denote elementwise array addition and multiplication, respectively.

\paragraph{\texorpdfstring{$\mathcal{R}_2$}{R2}: Propagating indexing through
einsums}
After $\mathcal{R}_1$, the indexing that selects a gradient component still
separates the inverse mass from the gradient einsum. The rule set
$\mathcal{R}_{2} = \{\mathsf{PropEinsumIdx}\}$ removes this separation by moving
basic indexing from the result of an einsum to its operands:
\begin{equation*}
  \begin{aligned}
    \mathsf{PropEinsumIdx}\colon\quad
    & \operatorname{index}\!\left(
      \boldsymbol{s};
      \operatorname{einsum}\!\left(
        \mathcal{I}^{\mathrm{out}},
        (\mathcal{I}^{\mathrm{in}, k})_{k=1}^{n};
        (A_k)_{k=1}^{n}
      \right)
    \right)
    \\
    & \quad\longrightarrow
    \operatorname{einsum}\!\left(
      \bigl(\mathcal{I}^{\mathrm{out}}\bigr)^{\prime},
      \bigl((\mathcal{I}^{\mathrm{in}, k})_{k=1}^{n}\bigr)^{\prime};
      \left(
        \operatorname{index}\!\left(\boldsymbol{s}^{A_k}; A_k\right)
      \right)_{k=1}^{n}
    \right).
  \end{aligned}
\end{equation*}%
where $(A_k)_{k=1}^{n}$ denotes the operand sequence, $\boldsymbol{s}$ denotes
the original indexing slices, and $\boldsymbol{s}^{A_k}$ denotes the projection
of $\boldsymbol{s}$ onto the axes of operand $A_k$. The output-index
specification $\mathcal{I}^{\mathrm{out}}$ and the input-index specifications
$(\mathcal{I}^{\mathrm{in}, k})_{k=1}^{n}$ are pattern variables. Their primed
counterparts denote the corresponding rewritten specifications that differ
only when integer indexing in $\boldsymbol{s}$ removes one or more axes.
For example, indexing the result of a matrix contraction can be propagated
to its operands as follows:
\[
  \operatorname{einsum}(ik,kj\to ij; A,B)[::2,3]
  \longrightarrow
  \operatorname{einsum}(ik,k\to i; A[::2,:],B[:,3]).
\]

\paragraph{\texorpdfstring{$\mathcal{R}_3$}{R3}: Fusing the inverse mass}
The inverse mass now acts directly on the face-mass, gradient, and divergence
einsums. The rule set $\mathcal{R}_{3} =
\{\mathsf{FuseFM},\mathsf{FuseGrad},\mathsf{FuseDiv}\}$
fuses it with each of them, respectively. With $d$,
$e$, $f$, $i$, $j$, $k$, and $r$ as pattern variables that can be matched with
the indices of an einsum, the three rules are
\begin{align}
  \mathsf{FuseFM}\colon\quad &
  \begin{aligned}[t]
    & \operatorname{einsum}\!\bigl(
      (e,i), ((e),(i,k),(e,k)); J^{\text{inv}}, D^{\text{inv}},
      \\
      & \qquad \operatorname{einsum}\!\left(
        (e,k), ((f,e),(k,f,j),(f,e,j)); J^{\text{FM}}, D^{\text{FM}}, u
    \right)\bigr)
    \\
    & \quad\longrightarrow
    \operatorname{einsum}\!\left(
      (e,i), ((f,e),(i,f,j),(f,e,j)); J, D, u
    \right)
  \end{aligned}
  \label{eq:fuse-fm}
  \\[1.25ex]
  \mathsf{FuseGrad}\colon\quad &
  \begin{aligned}[t]
    & \operatorname{einsum}\!\bigl(
      (e,i), ((e),(i,k),(e,k)); J^{\mathrm{inv}}, D^{\mathrm{inv}},
      \\
      & \qquad \operatorname{einsum}\!\left(
        (e,k), ((r,e),(r,k,j),(e,j)); J^{\mathrm{grad}}, D^{\mathrm{grad}}, u
    \right)\bigr)
    \\
    & \quad\longrightarrow
    \operatorname{einsum}\!\left(
      (e,i), ((r,e),(r,i,j),(e,j)); J, D, u
    \right)
  \end{aligned}
  \label{eq:fuse-grad}
  \\[1.25ex]
  \mathsf{FuseDiv}\colon\quad &
  \begin{aligned}[t]
    & \operatorname{einsum}\!\bigl(
      (e,i), ((e),(i,k),(e,k)); J^{\mathrm{inv}}, D^{\mathrm{inv}},
      \\
      & \qquad \operatorname{einsum}\!\left(
        (e,k), ((d,r,e),(r,k,j),(d,e,j)); J^{\mathrm{div}}, D^{\mathrm{div}}, u
    \right)\bigr)
    \\
    & \quad\longrightarrow
    \operatorname{einsum}\!\left(
      (e,i), ((d,r,e),(r,i,j),(d,e,j)); J, D, u
    \right).
  \end{aligned}
  \label{eq:fuse-div}
\end{align}
where $u$ and the original geometric and reference factors are pattern
variables denoting array nodes. The derived IR terms $J$ and $D$ are chosen to
preserve the value of the original expression. For $\mathsf{FuseFM}$, they are
\[
  J = J^{\text{inv}} \cdot J^{\text{FM}},
  \qquad
  D = \operatorname{einsum}\!\left(
    (i,f,j), ((i,k),(k,f,j)); D^{\text{inv}}, D^{\text{FM}}
  \right),
\]
where $\cdot$ denotes elementwise multiplication with \textsc{NumPy}-style
broadcasting. The terms $J$ and $D$ in the rules $\mathsf{FuseGrad}$ and
$\mathsf{FuseDiv}$ can be derived analogously.

Under our materialization policy, fusing other chained einsums can similarly
avoid temporary buffers. We focus on the inverse mass because it is a common
pattern in DG-FEM programs. The rules extend naturally to other operators, which
we leave for future work.

\subsection{Minimal Materialization with a Single Reachable Unmaterialized
Einsum}\label{sec:algorithm:materialization_policy}
A key characteristic of DG-FEM expression graphs (at least not those in tensor-product form)
is that the majority of computational cost arises from einsum operations. We
therefore prevent one einsum from being inlined into another. We do so by
adopting an einsum-facing materialization policy, such that a materialized
expression containing an einsum can take either of the following forms:
\begin{itemize}
  \item Bare einsum expressions, i.e., expressions of the form $y
    \gets e$, where $e$ is an einsum node.
  \item Einsum expressions composed with elementwise terms, i.e.,
    expressions of the form $z \gets f(y_1, \ldots, y_k, e)$, where
    $f$ is a composition of elementwise operations that do not broadcast $e$,
    $y_1, \ldots, y_k$ are materialized subexpressions, and $e$ is an einsum
    node.
\end{itemize}

We model the array-expression graph as
a directed graph $G=(V,E)$ representing the computational expression, with
$\preds(v)\subseteq V$ denoting the immediate predecessors of a node $v\in V$.
Let $V_{\mathrm{ein}}\subseteq V$ denote the set of einsum nodes, and let
$V_{\text{out}}\subseteq V$ denote the set of output nodes, i.e., the nodes
whose values are returned by the computation. We call an edge $(p,v)\in E$
\emph{fusible} if $v$ is an elementwise node that does not broadcast $p$ under
\textsc{NumPy} broadcasting semantics, i.e., if $\text{\sc Shape}(p)=\text{\sc
Shape}(v)$, and we denote the set of fusible edges by
$E_{\text{fusible}}\subseteq E$. In particular, edges into einsum, indirection,
and reshape nodes are not fusible.

\begin{definition}[Unmaterialized Einsums]
  Let $v \in V$ be a node in an array-expression graph $G=(V,E)$, and let
  $\mathcal{M}:V\to\{0,1\}$ denote the Boolean indicator of whether a node is
  materialized to a temporary buffer. The set of unmaterialized einsums
  contained in the expression of $v$ is defined by $\mathcal{U}_{\mathcal{M}}$
  as follows
  \begin{align}
    \mathcal{U}_{\mathcal{M}}(v)
    &=
    \begin{cases}
      \emptyset, & \text{if } \mathcal{M}(v)=1, \\
      \left(\{v\}\cap V_{\mathrm{ein}}\right) \cup
      \bigcup_{p \in \preds(v)} \mathcal{U}_{\mathcal{M}}(p), & \text{if }
      \mathcal{M}(v)=0.
    \end{cases}\label{eq:define_Ue}
  \end{align}
\end{definition}

\begin{definition}[At most one einsum materialization policy]
  Let $G=(V,E)$ be an array-expression graph with einsum nodes
  $V_{\mathrm{ein}}$, output nodes $V_{\mathrm{out}}$ and fusible edges
  $E_{\mathrm{fusible}}$. Our materialization policy, $\mathcal{M}^*$, minimizes
  the number of materialized nodes:
  \begin{align}
    \label{eq:materialization-minimization}
    \mathcal{M}^*
    = \argmin\limits_{\mathcal{M}:V\to\{0,1\}} \sum_{v\in V} \mathcal{M}(v),
  \end{align}
  where every $\mathcal{M}$ is subject to the following constraints:
  \begin{align}
    \label{eq:mat-policy-atmost-one-einsum-1}
    \Bigl|\bigcup_{p \in \preds(v)} \mathcal{U}_{\mathcal{M}}(p)\Bigr| &\le 1,
    && \forall v \in V,
    && \text{\small (at most one einsum)} \\
    \label{eq:mat-policy-atmost-one-einsum-2}
    \mathcal{U}_{\mathcal{M}}(p) &= \emptyset, && \forall (p,v) \in E
    \setminus E_{\mathrm{fusible}},
    && \text{\small (inlined only if fusible)} \\
    \label{eq:mat-policy-atmost-one-einsum-bc1}
    \mathcal{M}(v) &= 0, && \forall v \in V,\ \preds(v)=\emptyset,
    && \text{\small (inputs already stored)} \\
    \label{eq:mat-policy-atmost-one-einsum-bc2}
    \mathcal{M}(v) &= 1, && \forall v \in V_{\mathrm{out}},\
    \preds(v)\neq\emptyset.
    && \text{\small (outputs materialized)}
  \end{align}
  Together, \eqref{eq:mat-policy-atmost-one-einsum-1}
  and~\eqref{eq:mat-policy-atmost-one-einsum-2} ensure that each materialized
  expression contains at most one einsum and that no einsum is inlined into
  another.
\end{definition}

We solve~\eqref{eq:materialization-minimization} using an optimization
formulation based on satisfiability modulo theories (SMT), implemented with
Z3~\cite{leonardo2008z3}. For each $v\in V$, we introduce a Boolean variable
$\beta^{\text{mat}}_{v}$ that is true if and only if $v$ is materialized into a
buffer. For each $v\in V$ and einsum node $u\in V_{\mathrm{ein}}$, we
introduce a Boolean variable $\beta^{\text{ein}}_{v,u}$ that is true if and
only if $u\in\mathcal{U}_{\mathcal{M}}(v)$.

Materializing all einsum nodes and all output nodes with at least one
predecessor, while leaving all other nodes unmaterialized, yields a feasible
policy: $\mathcal{U}_{\mathcal{M}}(v)=\emptyset$ for every $v\in V$, so
that~\eqref{eq:mat-policy-atmost-one-einsum-1}
and~\eqref{eq:mat-policy-atmost-one-einsum-2} hold trivially, and both boundary
conditions are satisfied. Since $V$ is finite, the feasible set is finite and
nonempty, hence, the minimum in~\eqref{eq:materialization-minimization} is
attained.

\subsection{Fusing indexing nodes in an Array Expression
Graph}\label{sec:algorithm:indirection_fusion}
Compositions of gather operations occur frequently in DG-FEM expressions. For
example, volume degrees of freedom are gathered onto the interior faces of the
mesh and subsequently mapped to all faces, with boundary faces handled
separately. In array expression graphs, including \textsc{Pytato} IR, these
operations are represented using \textsc{NumPy}'s basic and advanced
indexing~\cite[Section~17.6]{oliphant2006guide}.
\suppref{app:index-fuse}
summarizes the indexing modes relevant to our rewrites.

We fuse indexing nodes using two complementary rewrites. The first,
$\mathsf{IndexFuse}$, moves an indexing operation through an unmaterialized
array operation $f$ to the operands of $f$. $\mathsf{IndexFuse}$'s form depends
on whether $f$ is an elementwise operation or itself an indexing operation. The
second, $\mathsf{FoldIndex}$, replaces the index expressions that
$\mathsf{IndexFuse}$ leaves behind with literals whenever their values are known
at compile time. Example~\ref{ex:idx-fuse} shows each of these steps on a small
expression.

\begin{example}\label{ex:idx-fuse}
  Let $x_1\in\mathbb{R}^{10}$ and $x_2\in\mathbb{R}^{1729}$ be input arrays,
  and let $q_1$ and $q_2$ be integer index arrays of lengths 1729 and 314,
  respectively, whose values are known at compile time. Using
  NumPy-style indexing notation, consider the expression
  $y=(x_1[q_1]+x_2)[q_2]$, whose intermediate nodes are unmaterialized.
  Let $q_{1,2}$ denote the value obtained by evaluating $q_1[q_2]$ at
  compile time.
  Propagating the outer indexing through the addition, composing the gathers,
  and folding the composed index yields
  \[
    \begin{aligned}
      (x_1[q_1]+x_2)[q_2]
      &\xrightarrow[\mathsf{IndexFuse}]{}
      (x_1[q_1])[q_2]+x_2[q_2] \\
      &\xrightarrow[\mathsf{IndexFuse}]{}
      x_1[q_1[q_2]]+x_2[q_2] \\
      &\xrightarrow[\mathsf{FoldIndex}]{}
      x_1[\operatorname{literal}(q_{1,2})]+x_2[q_2].
    \end{aligned}
  \]
  In the final expression, indexing is applied only to the input arrays
  $x_1$ and $x_2$, and the composed index $q_1[q_2]$ is stored as a literal
  rather than evaluated at run time.
\end{example}

We apply $\mathsf{IndexFuse}$ and $\mathsf{FoldIndex}$ together, as a single rule
set, until neither applies. \suppref{app:index-fuse} gives the precise
definitions of both rewrites.

After these array-level rewrites, we lower the resulting graph to scalar IR.
The following subsections describe how we fuse loops in this representation
and select database-backed optimizations for the resulting kernels
(Sections~\ref{sec:algorithm:batched_einsum_fusion}
and~\ref{sec:algorithm:database_retrieval}).

\subsection{Batched Einsum Loop Fusion
Algorithm}\label{sec:algorithm:batched_einsum_fusion}
As described in Section~\ref{sec:system_overview}, the scalar IR contains one
statement for each array to be materialized in a buffer, with each statement
belonging to a distinct loop nest. The materialization policy in
Section~\ref{sec:algorithm:materialization_policy} ensures that the right-hand
side of each statement contains either zero or one einsum subexpression. In this
section, we fuse these loop nests so that each resulting loop nest is perfect
and can be matched to a batched einsum, which is the form required by the
database retrieval in Section~\ref{sec:algorithm:database_retrieval}.

The transformation proceeds in three steps. First, we match each statement to an
einsum, treating a statement that contains no einsum as a trivial einsum that
copies its input. Second, we canonicalize the matched einsums, so that loops
playing the same role in isomorphic einsums can be identified with each other.
Third, we fuse loops that play the same role, in an order that keeps every
resulting loop nest perfect.

\paragraph{Matching statements to einsums}
Since each statement contains at most one einsum, a statement with an einsum can
be matched to it by inspecting the unique reduction node in its right-hand side.
Statements without an einsum are associated, by convention, with a ``copy''
einsum, such as $i\to i$, $ij\to ij$, or $ijk\to ijk$. This matching procedure
is formalized in~\cite[Section~7]{kulkarni2026feinsum} and illustrated below.

\begin{example}\label{ex:einsum-matching-example}
  Listing~\ref{lst:einsum-matching-example} takes $x\in\mathbb{R}^4$ and
  $B,C,D\in\mathbb{R}^{10\times4}$ as inputs. Statement $S_1$ scales $x$
  to produce $p$, and $S_2$, $S_3$, and $S_4$ use $p$ in the matrix-vector
  products $Bp$, $Cp$, and $Dp$, respectively. In the notation of
  Section~\ref{sec:background_einsum}, the two einsum patterns are
  \begin{equation}\label{eq:einsum-matching-example-solution}
    \begin{split}
      \mathcal{E}_1 &= \left(1, (j), (x), ((j))\right), \\
      \mathcal{E}_2(M) &= \left(2, (i), (M,p), ((i,j),(j))\right).
    \end{split}
  \end{equation}
  The scalar factor in $S_1$ leaves its copy pattern unchanged. In $S_4$,
  the pointwise term $q-r$ lies outside the reduction, so the matcher
  identifies the same matrix-vector product pattern as in $S_2$ and $S_3$.

  \par\addvspace{\medskipamount}
  {\centering
  \begin{minipage}{0.6\linewidth}
\begin{lstlisting}[style=pythonstyle, frame=lines, caption={Four scalar-IR statements in separate loop nests before fusion.},
label={lst:einsum-matching-example}]
(*@$\text{\sc Domain:}$@*)
(*@$\{[j_1]: 0\le j_1<4\}$@*)
(*@$\{[i_a,j_a]: 0\le i_a<10,\; 0\le j_a<4\}\qquad (a=2,3,4)$\vspace{1ex}\hrule\vspace{1ex}@*)
(*@$\text{\sc Statements:}$@*)
(*@$S_1\colon p[j_1] = 3x[j_1]$@*)
(*@$S_2\colon q[i_2] = \text{sum}(j_2, B[i_2,j_2] \cdot p[j_2])$@*)
(*@$S_3\colon r[i_3] = \text{sum}(j_3, C[i_3,j_3] \cdot p[j_3])$@*)
(*@$S_4\colon t[i_4] = \text{sum}(j_4, D[i_4,j_4] \cdot p[j_4]) + q[i_4] - r[i_4]$@*)
\end{lstlisting}
  \end{minipage}\par}
\end{example}

\paragraph{Canonicalizing the matched einsums}
Let $S^{\mathcal{E}}$ denote the mapping from statements to their associated
einsums. This mapping is not unique, because operationally equivalent einsums
may differ in index names, operand names, and operand ordering. For example,
statement $S_2$ of Example~\ref{ex:einsum-matching-example} could equally be
associated with
\[
  \mathcal{E}_2'(B) = \left(2, (k), (p,B), ((l),(k,l))\right),
\]
which is obtained from $\mathcal{E}_2(B)$ by the substitution
$\{i\mapsto k, j\mapsto l\}$ followed by swapping the two operands together
with their input-index lists. To identify the loops of $S_2$, $S_3$, and $S_4$
with each other, we therefore need a representation that is independent of
these choices.

\cite{kulkarni2026feinsum} formalizes this equivalence as
\emph{einsum isomorphism} and introduces a canonical form for batched einsum
expressions. Following that notation, let $\mathcal{C}$ denote the
canonicalization map. We define the canonical statement-to-einsum mapping
$S^{\mathcal{E},\mathrm{canon}}$ by
\[
  S^{\mathcal{E},\mathrm{canon}}[s]
  = \mathcal{C}\!\left(S^{\mathcal{E}}[s]\right)
\]
for every statement $s$. Statements whose associated einsums are isomorphic
are therefore assigned the same canonical form. In
Example~\ref{ex:einsum-matching-example}, statements $S_2$, $S_3$, and $S_4$
are all assigned the same canonical einsum.

Matching statements to einsums also classifies the loops of the kernel. Before
fusion, each statement belongs to its own loop nest, so every loop induction
variable surrounds exactly one statement. Matching a statement $s$ to its
canonical einsum $S^{\mathcal{E},\mathrm{canon}}[s]$ therefore identifies each
induction variable surrounding $s$, whether it iterates over an output index or
a reduction index, with exactly one index of that einsum. This holds because the
materialization policy lets an unmaterialized einsum reach the right-hand side
of $s$ only along fusible edges, i.e., through elementwise operations that do
not broadcast it, so the elementwise terms of $s$ introduce no loops beyond the
indices of its einsum. We record this
correspondence as a map $\iota$ from induction variables to pairs $(e,i)$, where
$e$ is the canonical einsum of the enclosing statement and $i$ is the matching
index of $e$. For example, statement $S_2$ of
Example~\ref{ex:einsum-matching-example} is matched to $\mathcal{E}_2(B)$
in~\eqref{eq:einsum-matching-example-solution}, in which the loop variable $j_2$
corresponds to the reduction index $j$. Hence,
$\iota[j_2]=\bigl(\mathcal{C}(\mathcal{E}_2(B)),\sigma[j]\bigr)$, where $\sigma$
is the index renaming that takes $\mathcal{E}_2(B)$ to its canonical form.

\paragraph{Fusion criteria}
We extend the unweighted loop-fusion algorithm~\cite{kennedy1994maximizing} to
produce loop nests that can be matched to batched einsums. We consider loops for
fusion only if $\iota$ assigns their induction variables the same pair $(e,i)$,
so that the fused loop represents index $i$ in every instance of $e$ in the
batch. In addition to the dependence-based legality checks of the unweighted
algorithm, we require that a producer and its consumer remain in separate loop
nests, since the instances of a batched einsum must be mutually independent.
Let $s(\ell)$ denote the statement enclosed by loop $\ell$ before fusion, and
let $R_s$ and $W_s$ denote the sets of variables read and written by statement
$s$. Two candidate loops are infusible whenever either statement reads a
variable written by the other. This gives the predicate
\begin{equation}
  \operatorname{Infusible}(\ell,m)
  \quad\Longleftrightarrow\quad
  W_{s(\ell)} \cap R_{s(m)} \ne \emptyset
  \quad\lor\quad
  W_{s(m)} \cap R_{s(\ell)} \ne \emptyset .
  \label{eq:batched-einsum-infusible}
\end{equation}
In Example~\ref{ex:einsum-matching-example}, $S_2$ and $S_3$ share the input
$p$ and write distinct outputs, so~\eqref{eq:batched-einsum-infusible} does not
prevent their fusion. Statement $S_4$ has the same canonical einsum, but its
read set includes $q$ and $r$, the outputs of $S_2$ and $S_3$. Thus,
\eqref{eq:batched-einsum-infusible} excludes fusion of $S_4$ with either
producer at every index, including the output index $i$.

\paragraph{Canonical loop order}
Fusing loops that share a pair $(e,i)$ does not, by itself, yield perfect loop
nests: if two loop nests order their loops differently, then loops sharing a
pair sit at different depths. We therefore permute every loop nest into a common
order before fusion. For an einsum $e=\bigl(\mathcal{I}^{\mathrm{out}},
(\mathcal{I}^{\mathrm{in},k})_{k=1}^{n}\bigr)$, we define a total order on the
indices of $e$, called $\prec_e$, that lists the output indices in the order
they appear in $\mathcal{I}^{\mathrm{out}}$, followed by the reduction indices
in the order of their first appearance in $\mathcal{I}^{\mathrm{in},1}, \ldots,
\mathcal{I}^{\mathrm{in},n}$. For example, for the matrix-product einsum in
Section~\ref{sec:background_einsum}, $i\prec j\prec k$. Then, for every statement
matched to the canonical einsum $e$, we permute the loops of its enclosing loop
nest so that, from outermost to innermost, they follow $\prec_e$. Permuting the
loops corresponding to output indices of an einsum does not violate any data
dependences, as these loops do not exhibit loop-carried dependences. Further,
permuting the loops corresponding to the reduction indices only reassociates the
sum. After this permutation, loops sharing a pair $(e,i)$ reside at the same
depth in their nests.

\algrenewcommand{\alglinenumber}[1]{\footnotesize#1}
\begin{algorithm}[ht]
  \caption{Batched einsum loop fusion}
  \label{alg:batched-einsum-loop-fusion}
  \begin{algorithmic}[1]
    \Require Scalar-IR kernel $K$
    \Ensure Fused kernel $K'$
    \Procedure{BatchedEinsumLoopFusion}{$K$}
    \State $\iota\gets$ map from each induction variable of $K$ to its
    (canonical einsum, index) pair
    \State $\mathcal{L}\gets\bigl\{(e,i)\mapsto
    \{\ell\in\operatorname{dom}(\iota):\iota[\ell]=(e,i)\}
    \;:\; (e,i)\in\operatorname{im}(\iota)\bigr\}$
    \label{alg:line:preimage}
    \State $K'\gets K$ with the loops of each nest permuted to follow $\prec_e$
    \label{alg:line:permute}
    \For{each $(e,i)\in\operatorname{keys}(\mathcal{L})$, in increasing $\prec_e$ order of $i$}
    \label{alg:line:fusion-loop}
    \State $K'\gets$ \Call{UnweightedLoopFusion}{$K'$, $\mathcal{L}[e,i]$,
    $\operatorname{Infusible}$}\Comment{See~\cite{kennedy1994maximizing}.}
    \EndFor
    \State \Return $K'$
    \EndProcedure
  \end{algorithmic}
\end{algorithm}

\paragraph{The fusion algorithm}
Algorithm~\ref{alg:batched-einsum-loop-fusion} combines these steps.
Line~\ref{alg:line:preimage} groups the candidate loops by their pair $(e,i)$.
Line~\ref{alg:line:permute} permutes each loop nest so that its loops, from
outermost to innermost, follow $\prec_e$.
Line~\ref{alg:line:fusion-loop} then visits the indices of each einsum in
increasing $\prec_e$ order, so that loop nests are fused from the outside in.
For each pair $(e,i)$, the fusion routine builds groups of sequential loops
greedily. A candidate joins a group only if it passes the usual fusion legality
checks and \eqref{eq:batched-einsum-infusible} is false for every pair
consisting of the candidate and a loop already in the group. Hence, $K'$
contains only perfect loop nests, each of which can be matched to a batched
einsum.

Applied to Example~\ref{ex:einsum-matching-example}, the algorithm fuses $S_2$
and $S_3$ over both $i$ and $j$, while $S_4$ remains separate, since it
consumes the outputs of $S_2$ and $S_3$ and is therefore infusible with both
by~\eqref{eq:batched-einsum-infusible}. The resulting
kernel has three perfect loop nests, containing $\{S_1\}$, $\{S_2,S_3\}$, and
$\{S_4\}$, which are matched to a copy einsum, a batch of two matrix-vector
products, and a single matrix-vector product, respectively. Each of these loop
nests is then optimized as described in
Section~\ref{sec:algorithm:database_retrieval}.

\subsection{Database retrieval for optimizing Batched Einsum
kernels}\label{sec:algorithm:database_retrieval}
Following the loop-fusion procedure in
Section~\ref{sec:algorithm:batched_einsum_fusion}, each loop nest in the
resulting kernel can be identified as a batched einsum. This correspondence
enables us to retrieve pre-tuned transformation plans from the \textsc{Feinsum}
database~\cite{kulkarni2026feinsum}. The transformation spaces used for these
plans are described in
\suppref{app:batched-einsum-transformation-spaces}. High-performing candidates within these spaces were
identified using the \textsc{OpenTuner} autotuning
framework~\cite{opentuner2014jansel}.

\section{Experimental Results}\label{sec:experimental-results}
In this section, we perform experiments to answer four key research questions.
\begin{itemize}
  \item \textbf{RQ1 (Comparison with General-Purpose Array Systems)}
    Do the DG-FEM-specific transformations of Section~\ref{sec:algorithm} yield
    performance improvements over state-of-the-art array programming systems,
    such as JAX?

  \item \textbf{RQ2 (Comparison with a Handwritten DG-FEM
    Implementation)} Can the transformation algorithm presented in
    Section~\ref{sec:algorithm} match the performance of a handwritten DG-FEM
    solver, such as \textsc{libParanumal}?

  \item \textbf{RQ3 (Ablation of Transformation Phases)} How does
    each transformation phase described in Section~\ref{sec:algorithm}
    contribute to the solver's throughput?

  \item \textbf{RQ4 (Compilation times)} How expensive is the process
    of transforming the array IR to GPU kernels, and how much time
    is spent in each phase of Section~\ref{sec:algorithm}?

\end{itemize}

To answer these questions, we perform a series of experiments in which we
evaluate the floating-point throughput of right-hand-side (RHS) operators
arising from PDEs seen in real-world applications. We conduct these experiments on two NVIDIA
GPUs: the Titan V~\cite{jia2018volta} and the H200 NVL~\cite{luo2024hopper}. On
both devices, we use the NVIDIA CUDA Toolkit version 13.1 and configure
\textsc{Loopy} to target OpenCL. We compile the generated OpenCL kernels using
the OpenCL kernel compiler available in the CUDA Toolkit. For the comparisons
with general-purpose array systems, we use \textsc{CuPy} version 14.2 and
\textsc{JAX} version 0.9.2.

For each PDE, we compute the floating-point operation count $F$ for a single RHS
evaluation by traversing the nodes of the corresponding traced array expression
graph. For ternary nodes that represent predicated expressions, we count the
operations in both branches as if both were evaluated unconditionally. For
einsum expressions, we use the minimum operation counts reported by
\textsc{Opt-Einsum}~\cite{opteinsum2018Smith}. To measure the wall-clock
execution time, we first perform five warm-up runs to mitigate transient timing
effects. We then collect timing measurements until at least 15 timed runs have
been completed, and their cumulative runtime is at least 0.2 seconds. We denote
the arithmetic mean of these measurements by $t_{\text{wall}}$ and report the
floating-point throughput as $\frac{F}{t_{\text{wall}}}$.

\subsection{Comparison with General-Purpose Array
Systems}\label{sec:experimental-results-rq1}
To address RQ1, we evaluate the performance of DG-FEM operators for the wave
equation, the Euler equations, and Maxwell's equations. Each problem is solved
in a three-dimensional rectangular cavity discretized with tetrahedral elements
using our DG-FEM framework, \textsc{grudge}, described in
Section~\ref{sec:system_overview}. The experiments use polynomial degrees 1
through 4. For each polynomial degree, we choose the mesh refinement level to
obtain approximately 3 million degrees of freedom per field on the Titan V and
20 million degrees of freedom per field on the H200 NVL. Nodal values are
represented using double-precision floating-point numbers, and integer-valued
data, such as indirection maps, are represented using 64-bit integers.

%
Figure~\ref{fig:rq1} compares the floating-point throughput achieved when
evaluating the DG-FEM operators using \textsc{CuPy}, \textsc{JAX}, and our array
system, which implements the transformation strategy described in
Section~\ref{sec:algorithm}. We use the array context switching mechanism in
\textsc{grudge} to evaluate the same operator description with each array
system, so that all systems evaluate the same discrete operator for each test
case. For \textsc{JAX}, we compile the entire array expression of the RHS
operator into a single function that is decorated with \texttt{jax.jit}, and we
enable 64-bit floating-point arithmetic so that all systems compute in double
precision. In both \textsc{CuPy} and \textsc{JAX}, we invoke einsum operations
with the optimal contraction path selected. To verify that all array systems
compute the same result, we compare the output of each system, including ours,
against a reference evaluation of the same operator with \textsc{NumPy}. For
every test case, we validated that each entry $x_i$ of the output satisfies
$|x_i - x_i^{\mathrm{ref}}| \le 10^{-7}\,|x_i^{\mathrm{ref}}|$, where
$x^{\mathrm{ref}}$ denotes the reference result computed using \textsc{NumPy}.

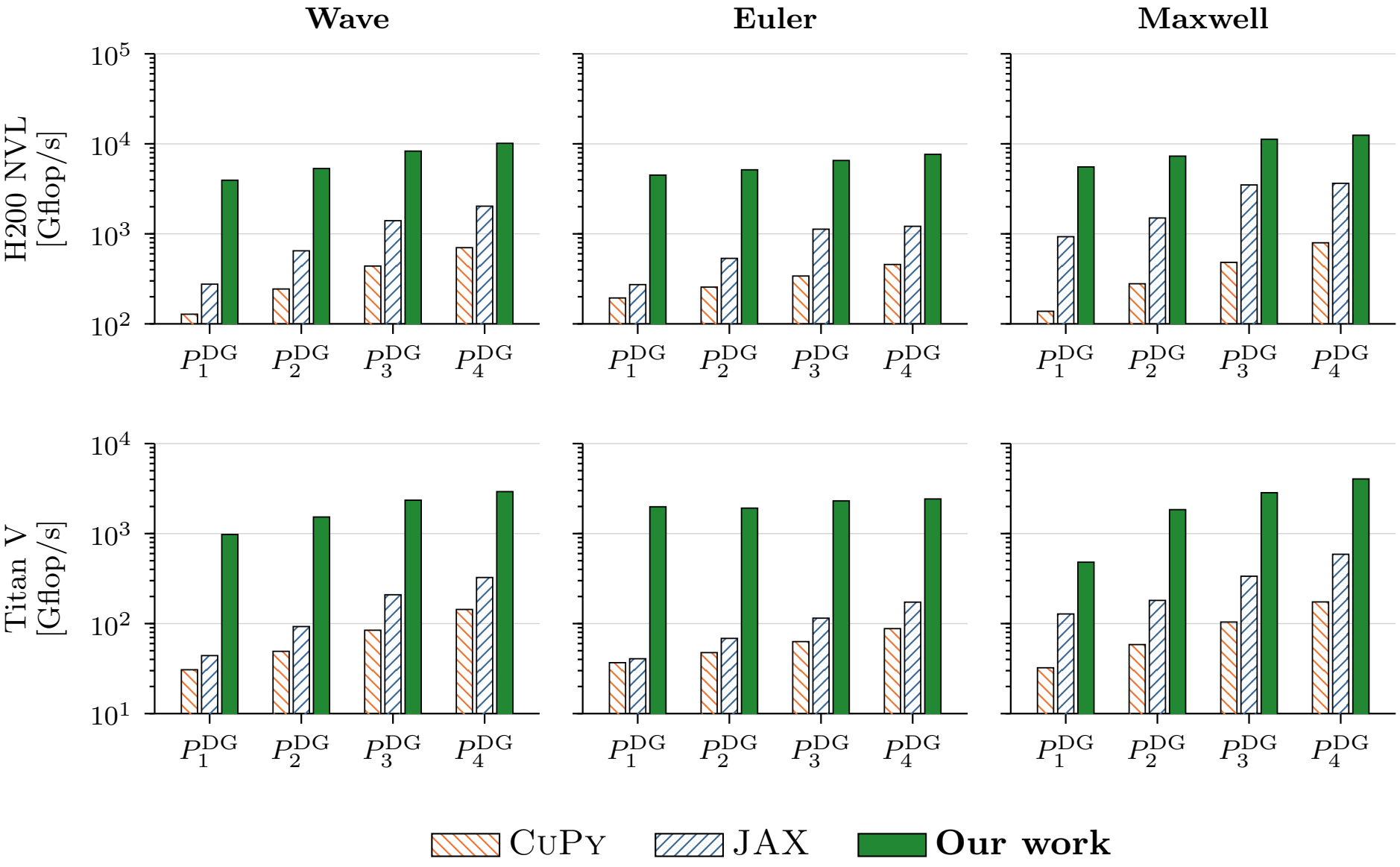
\begin{figure}
  \centering
  \begin{tikzpicture}[scale=0.85]

    \definecolor{cupycolor}{HTML}{EE7733}
    \definecolor{jaxcolor}{HTML}{4477AA}
    \definecolor{workcolor}{HTML}{228833}

    \pgfplotsset{
      panel/.style={
        ybar=1.2pt, area legend,          
        bar width=4.8pt,
        width=5.6cm,
        height=4.4cm,
        ymode=log,
        log basis y=10,
        symbolic x coords={P1,P2,P3,P4},
        xtick=data,
        xticklabels={$P_1^{\text{DG}}$,$P_2^{\text{DG}}$,$P_3^{\text{DG}}$,$P_4^{\text{DG}}$},
        enlarge x limits=0.2,
        tick label style={font=\footnotesize},
        label style={font=\small},
        title style={font=\small\bfseries, yshift=-2pt},
        ylabel style={align=center},
        axis x line*=bottom,
        axis y line*=left,
        axis line style={black, line width=0.5pt},
        tick align=outside,
        major tick length=3pt,
        minor tick length=1.5pt,
        tick style={black, line width=0.5pt},
        ymajorgrids=true,
        major grid style={gray!35, line width=0.3pt},
        yminorgrids=false,
        scaled y ticks=false,
        every axis plot/.append style={line width=0.4pt, draw=black},
      },
      h200/.style={ymin=1e2, ymax=1e5},
      titan/.style={ymin=1e1, ymax=1e4},
      cupy/.style={
        fill=cupycolor!45, pattern=north west lines, pattern color=cupycolor,
      },
      jax/.style={
        fill=jaxcolor!70, pattern=north east lines, pattern
        color=jaxcolor!90!black,
      },
      ourwork/.style={
        fill=workcolor,
      },
    }

    \begin{groupplot}[
        group style={
          group size=3 by 2,
          horizontal sep=0.45cm,
          vertical sep=1.25cm,
          x descriptions at=all,
          y descriptions at=edge left,
        },
        panel,
      ]


      \nextgroupplot[
        h200,
        title={Wave},
        ylabel={{H200 NVL}\\[-1pt] [Gflop/s]},
        legend to name=sharedlegend,
        legend columns=3,
        legend style={
          draw=none, font=\small,
          /tikz/every even column/.append style={column sep=10pt},
        },
      ]
      \addplot[cupy] coordinates {(P1,128) (P2,244) (P3,439) (P4,702)};
      \addlegendentry{\textsc{CuPy}}
      \addplot[jax] coordinates {(P1,276) (P2,648) (P3,1400) (P4,2030)};
      \addlegendentry{\textsc{JAX}}
      \addplot[ourwork] coordinates {(P1,3945) (P2,5320) (P3,8310) (P4,10140)};
      \addlegendentry{\bf Our work}

      \nextgroupplot[h200, title={Euler}]
      \addplot[cupy] coordinates {(P1,194) (P2,256) (P3,340) (P4,457)};
      \addplot[jax] coordinates {(P1,273) (P2,534) (P3,1127) (P4,1213)};
      \addplot[ourwork] coordinates {(P1,4496) (P2,5150) (P3,6536) (P4,7648)};

      \nextgroupplot[h200, title={Maxwell}]
      \addplot[cupy] coordinates {(P1,138) (P2,279) (P3,482) (P4,796)};
      \addplot[jax] coordinates {(P1,930) (P2,1501) (P3,3497) (P4,3645)};
      \addplot[ourwork] coordinates {(P1,5545) (P2,7308) (P3,11262) (P4,12475)};


      \nextgroupplot[
        titan,
        ylabel={{Titan V}\\[-1pt][Gflop/s]},
      ]
      \addplot[cupy] coordinates {(P1,30.7) (P2,49.2) (P3,84.4) (P4,143.6)};
      \addplot[jax] coordinates {(P1,44.1) (P2,92.7) (P3,209.2) (P4,325.2)};
      \addplot[ourwork] coordinates {(P1,978.0) (P2,1529.0)
      (P3,2351.5) (P4,2927.2)};

      \nextgroupplot[titan]
      \addplot[cupy] coordinates {(P1,36.8) (P2,47.6) (P3,63.1) (P4,87.9)};
      \addplot[jax] coordinates {(P1,40.7) (P2,68.5) (P3,114.9) (P4,173.2)};
      \addplot[ourwork] coordinates {(P1,1987.3) (P2,1919.3)
      (P3,2312.0) (P4,2426.0)};

      \nextgroupplot[titan]
      \addplot[cupy] coordinates {(P1,32.3) (P2,58.5) (P3,104.1) (P4,174.1)};
      \addplot[jax] coordinates {(P1,128.0) (P2,181.0) (P3,336.2) (P4,589.4)};
      \addplot[ourwork] coordinates {(P1,481.3) (P2,1846.4)
      (P3,2848.2) (P4,4049.0)};

    \end{groupplot}

    \node[anchor=north] at ($(group c2r2.south)+(0,-0.9cm)$)
    {\pgfplotslegendfromname{sharedlegend}};
  \end{tikzpicture}
  \caption{Floating-point throughput for a single RHS evaluation of
    the wave equation, the Euler equations, and Maxwell's equations using
  different array systems on the H200 NVL and Titan V GPUs.}\label{fig:rq1}
\end{figure}

Figure~\ref{fig:rq1} highlights two key results. First, our array system
achieves a geometric-mean speedup of $25.1\times$ over \textsc{CuPy}, an
eager-evaluation array system. For each baseline, we compute the ratio of our
system's throughput to the baseline throughput for each combination of PDE,
polynomial degree, and GPU. We take the geometric mean of these 24 ratios. This
result is consistent with the advantages of lazy evaluation, which exposes a
global view of the computation and enables compiler optimizations such as
kernel fusion. Second, our system achieves a geometric-mean speedup of
$9.4\times$ over \textsc{JAX}, a lazy-evaluation array system, across the same
cases. This comparison demonstrates the performance benefits of the
DG-FEM-specific transformations described in Section~\ref{sec:algorithm}
relative to the general-purpose optimizations provided by \textsc{JAX}.

The number of kernel launches required for a given workload provides insight
into the execution strategy of an array system. Kernel fusion can reduce both
launch overhead and memory traffic by avoiding the materialization of
intermediate arrays, which is particularly beneficial for memory-bound
workloads. Table~\ref{tab:kernel-launches} reports the number of kernel launches
required by each array system for a single RHS evaluation.

\begin{table}[t]
  \centering
  \begin{tabular}{lccc}
    \toprule
    & \textsc{CuPy} & \textsc{JAX}
    & Our work \\ \midrule
    Wave    &        270                     &  22
    &    3      \\
    Euler   &        874                     &  49
    &    2      \\
    Maxwell &        640                     &  43
    &    2      \\ \bottomrule
  \end{tabular}
  \caption{Number of kernel launches for a single RHS evaluation
  using each array system, as reported by NVIDIA Nsight Compute.}
  \label{tab:kernel-launches}
\end{table}

\subsection{Comparison with a Handwritten DG-FEM
Implementation}\label{sec:experimental-results-rq2}
To address RQ2, we compare two implementations of an acoustics solver: one
implemented in \textsc{grudge} using our array system and the transformations
described in Section~\ref{sec:algorithm}, and the other provided by
\textsc{libParanumal}, a state-of-the-art DG-FEM solver with hand-optimized GPU
kernels. Both implementations use the same discretization, mesh, and boundary
conditions to ensure a consistent comparison. We select the mesh refinement
level to obtain approximately 3 million degrees of freedom (DOFs) per scalar
field on the Titan V and 20 million DOFs per scalar field on the H200 NVL. We
report throughput in DOFs processed per second, defined as
$N_{\mathrm{DOF}}/t_{\text{wall}}$, where $N_{\mathrm{DOF}}$ denotes the total
number of DOFs across all fields and $t_{\text{wall}}$ denotes the mean
wall-clock time for a single RHS evaluation. We measure $t_{\text{wall}}$ using
the timing procedure described in Section~\ref{sec:experimental-results}.
Figure~\ref{fig:rq2} presents the throughput comparison.

\begin{figure}
  \centering
  \begin{tikzpicture}[scale=0.75]
    \definecolor{paranumalcolor}{HTML}{4477AA}
    \definecolor{workcolor}{HTML}{228833}
    \pgfplotsset{
      rqtwopanel/.style={
        ybar=1.2pt, area legend,
        bar width=8pt,
        width=7cm,
        height=5cm,
        ymin=0,
        symbolic x coords={P1,P2,P3,P4},
        xtick=data,
        xticklabels={$P_1^{\text{DG}}$,$P_2^{\text{DG}}$,$P_3^{\text{DG}}$,$P_4^{\text{DG}}$},
        enlarge x limits=0.2,
        tick label style={font=\footnotesize},
        label style={font=\small},
        title style={font=\small\bfseries, yshift=-2pt},
        axis x line*=bottom,
        axis y line*=left,
        axis line style={black, line width=0.5pt},
        tick align=outside,
        major tick length=3pt,
        tick style={black, line width=0.5pt},
        ymajorgrids=true,
        major grid style={gray!35, line width=0.3pt},
        scaled y ticks=false,
        every axis plot/.append style={line width=0.4pt, draw=black},
      },
      paranumal/.style={
        fill=paranumalcolor!70, pattern=north east lines,
        pattern color=paranumalcolor!90!black,
      },
      rqtwowork/.style={fill=workcolor},
    }
    \begin{groupplot}[
        group style={group size=2 by 1, horizontal sep=1.2cm},
        rqtwopanel,
      ]
      \nextgroupplot[
        title={H200 NVL},
        ylabel={DOF throughput\\[-1pt] [Gdof/s]},
        ylabel style={align=center},
        ymax=40,
        ytick={0,10,20,30,40},
        legend to name=rqtwosharedlegend,
        legend columns=2,
        legend style={
          draw=none, font=\small,
          /tikz/every even column/.append style={column sep=10pt},
        },
      ]
      \addplot[paranumal] coordinates
      {(P1,29.31) (P2,33.56) (P3,29.03) (P4,21.97)};
      \addlegendentry{\textsc{libParanumal}}
      \addplot[rqtwowork] coordinates
      {(P1,36.68) (P2,25.94) (P3,28.64) (P4,24.25)};
      \addlegendentry{Our work}

      \nextgroupplot[
        title={Titan V},
        ymax=11,
        ytick={0,2,4,6,8,10},
      ]
      \addplot[paranumal] coordinates
      {(P1,8.2153) (P2,9.8176) (P3,9.9851) (P4,8.3245)};
      \addplot[rqtwowork] coordinates
      {(P1,9.117) (P2,7.968) (P3,8.957) (P4,7.821)};
    \end{groupplot}
    \node[anchor=north] at ($(group c1r1.south)!0.5!(group
    c2r1.south)+(0,-0.9cm)$)
    {\pgfplotslegendfromname{rqtwosharedlegend}};
  \end{tikzpicture}
  \caption{DOF throughput for a single RHS evaluation of the acoustics
    operator using \textsc{libParanumal} and our array system on the H200 NVL
  and Titan V GPUs.}
  \label{fig:rq2}
\end{figure}
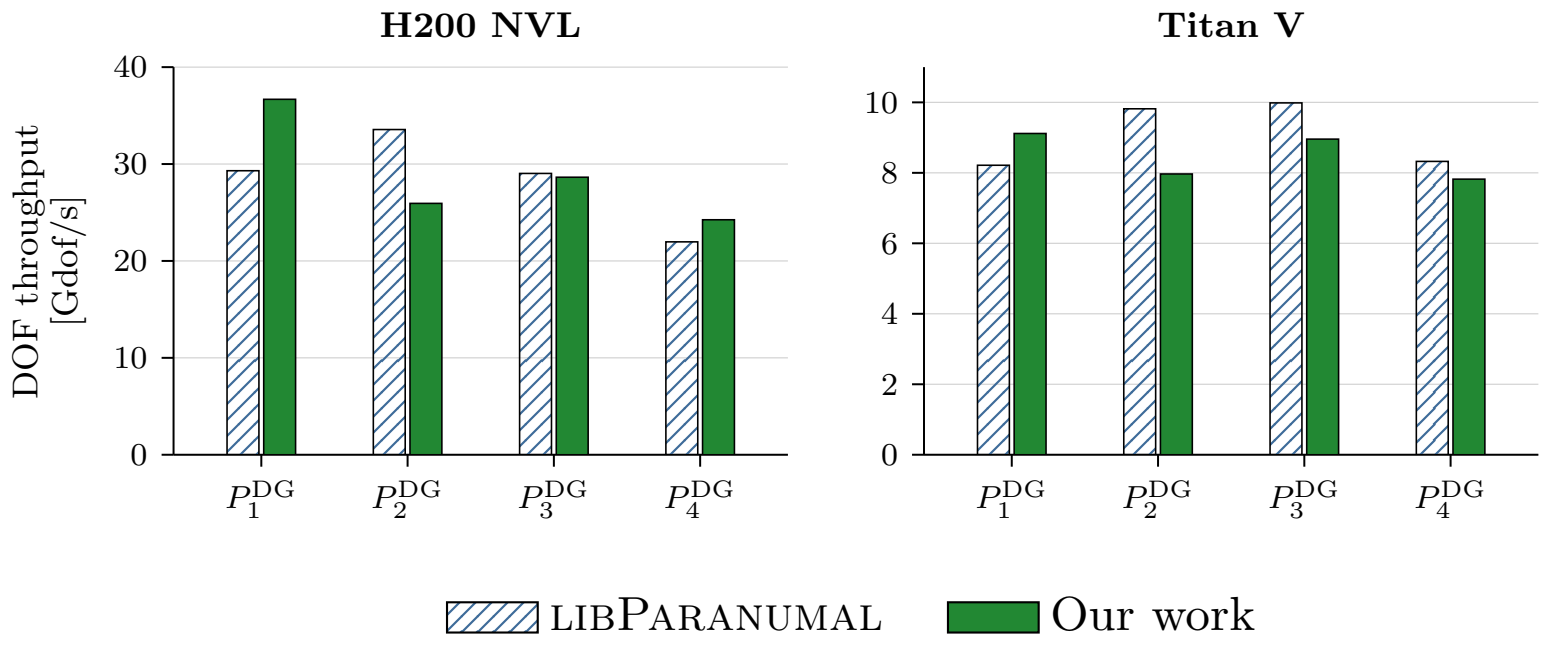

Figure~\ref{fig:rq2} shows that our automated approach to generating GPU kernels
from high-level array expressions achieves DOF throughput comparable to that
of \textsc{libParanumal}. Across all polynomial degrees and both GPUs, the
geometric mean of the throughput ratios of our array system to
\textsc{libParanumal} is $0.97$.

\subsection{Ablation of Transformation
Phases}\label{sec:experimental-results-rq3}
To address RQ3, we evaluate the contribution of each transformation phase in
Section~\ref{sec:algorithm} through an ablation study. We use the wave equation
as a representative DG-FEM workload for this study. For polynomial degrees 1
through 4, we disable one phase at a time while retaining all other phases. We
compare each ablated configuration with the baseline in which all five phases
are enabled, using the same discretization, mesh, hardware, and timing procedure
for each comparison.

We quantify the effect of disabling phase $s$ using the normalized
floating-point throughput
\begin{equation}
  Q_s = \frac{(\text{flop/s})_{\neg s}}{(\text{flop/s})_{\mathrm{all}}},
  \qquad
  s\in\{\mathrm{mass},\mathrm{mat},\mathrm{idx},\mathrm{loop},\mathrm{prl}\},
  \label{eq:ablation-throughput-ratio}
\end{equation}
where $(\text{flop/s})_{\neg s}$ denotes the floating-point throughput with only
phase $s$ disabled and $(\text{flop/s})_{\mathrm{all}}$ denotes the throughput
with all phases enabled. Recall that the baseline throughput
$(\text{flop/s})_{\mathrm{all}}$ is reported in
Section~\ref{sec:experimental-results-rq1}. Throughput is measured using the
procedure described in Section~\ref{sec:experimental-results}. A value of
$Q_s<1$ indicates that omitting phase $s$ reduces throughput and smaller values
indicate a larger performance penalty.

The phase labels denote inverse-mass fusion ($\mathrm{mass}$,
Section~\ref{sec:algorithm:algebraic_rewrites}), the materialization policy
($\mathrm{mat}$, Section~\ref{sec:algorithm:materialization_policy}),
indexing-node fusion ($\mathrm{idx}$,
Section~\ref{sec:algorithm:indirection_fusion}), batched einsum loop fusion
($\mathrm{loop}$, Section~\ref{sec:algorithm:batched_einsum_fusion}), and
retrieval of pre-tuned transformation plans ($\mathrm{prl}$, short for
parallelization, Section~\ref{sec:algorithm:database_retrieval}). Disabling
$\mathrm{mass}$, $\mathrm{idx}$, or $\mathrm{loop}$ simply omits the
corresponding rewrites. Omitting $\mathrm{mat}$ or $\mathrm{prl}$ outright,
however, would not yield an informative comparison: without a materialization
policy, inlining every intermediate result would incur substantial
recomputation, and without parallelization, each kernel would execute on a
single processing element of the GPU, so that both configurations would produce
vanishingly small values of $Q_s$. We therefore replace each of these two phases
with a simple default. In place of $\mathrm{mat}$, we use the materialization
policy of~\cite{diener2025mirge}, which materializes a node if it has more than
one materialized predecessor and more than one successor. In place of
$\mathrm{prl}$, we assign the computation of each entry of every output and
materialized array to one thread and use a thread-block size of 32.
Consequently, $Q_{\mathrm{mat}}$ and $Q_{\mathrm{prl}}$ quantify the benefit of
each phase relative to these defaults. Table~\ref{tab:transformation-ablation}
summarizes the normalized throughput for each GPU, polynomial degree, and
ablated phase.

\begin{table}[t]
  \centering
  \setlength{\tabcolsep}{3.5pt}
  \begin{tabular}{@{}lrrrrr@{\hspace{1.5em}}rrrrr@{}}
    \toprule
    & \multicolumn{5}{c}{H200 NVL} & \multicolumn{5}{c}{Titan V} \\
    \cmidrule(lr){2-6}\cmidrule(l){7-11}
    Function space & $Q_{\mathrm{mass}}$ & $Q_{\mathrm{mat}}$
    & $Q_{\mathrm{idx}}$ & $Q_{\mathrm{loop}}$ & $Q_{\mathrm{prl}}$
    & $Q_{\mathrm{mass}}$ & $Q_{\mathrm{mat}}$ & $Q_{\mathrm{idx}}$
    & $Q_{\mathrm{loop}}$ & $Q_{\mathrm{prl}}$ \\
    \midrule
    $P_1^{\text{DG}}$ & 0.03 & 0.03 & 0.81 & 0.04 & 0.08
    & 0.10 & 0.07 & 0.84 & 0.11 & 0.20 \\
    $P_2^{\text{DG}}$ & 0.06 & 0.06 & 0.87 & 0.06 & 0.11
    & 0.08 & 0.08 & 0.88 & 0.08 & 0.13 \\
    $P_3^{\text{DG}}$ & 0.04 & 0.05 & 0.85 & 0.05 & 0.06
    & 0.09 & 0.12 & 0.79 & 0.10 & 0.11 \\
    $P_4^{\text{DG}}$ & 0.04 & 0.04 & 0.92 & 0.05 & 0.05
    & 0.06 & 0.07 & 0.77 & 0.06 & 0.08 \\
    \bottomrule
  \end{tabular}
  \caption{Normalized floating-point throughput for the wave-equation RHS
    operator when disabling one transformation phase at a time. Each $Q_s$ is
    the throughput with phase $s$ disabled, normalized by the throughput with
  all five phases enabled.}\label{tab:transformation-ablation}
\end{table}

Table~\ref{tab:transformation-ablation} shows that disabling any individual
phase reduces throughput across all polynomial degrees and both GPUs,
demonstrating that each phase contributes to performance. Disabling inverse-mass
fusion, the materialization policy, batched einsum loop fusion, or retrieval of
pre-tuned transformation plans incurs substantially larger throughput losses
than disabling indexing-node fusion. These results reflect both each phase's
contribution and its interactions with the remaining phases. For example,
disabling batched einsum loop fusion reduces the opportunities to exploit
pre-tuned transformation plans for fused batched einsums through database
retrieval. In contrast, indexing-node fusion provides a complementary
optimization that reduces memory loads without changing the number of kernel
launches or the ability to identify kernels as batched einsums.

\subsection{Compilation Times}
To address RQ4, we measure the wall-clock time spent in each compilation phase
described in Section~\ref{sec:algorithm}. Compilation is performed on the host
CPU. We benchmark our \textsc{Python}-based compiler toolkit using
\textsc{Python} 3.14 on Ubuntu 25.10 with a consumer-grade AMD Ryzen 7 5800HS
processor. Table~\ref{tab:compilation-times} reports the time spent in each
phase.

\begin{table}[t]
  \centering
  \begin{tabular}{@{}lrrr@{}}
    \toprule
    Compilation stage & Wave & Euler & Maxwell \\
    \midrule
    Inverse-mass fusion              & 0.01 & 0.08 & 0.04 \\
    Materialization                  & 0.82 & 3.25 & 2.40 \\
    Indirection fusion               & 0.08 & 0.25 & 0.19 \\
    Scalar IR generation             & 2.12 & 2.18 & 2.61 \\
    Loop fusion                      & 0.90 & 3.61 & 1.25 \\
    Batched einsum kernel transforms & 1.54 & 5.90 & 2.86 \\
    GPU kernel code generation       & 2.66 & 0.88 & 1.50 \\
    \midrule
    Total                            & 8.13 & 16.15 & 10.85 \\
    \bottomrule
  \end{tabular}
  \caption{Wall-clock time (s) spent in each compilation stage for the array
    expression graphs of the DG-FEM operators for the wave equation, the Euler
  equations, and Maxwell's equations, measured on an AMD Ryzen 7 5800HS CPU.}
  \label{tab:compilation-times}
\end{table}

The compilation times reported in Table~\ref{tab:compilation-times} depend
primarily on the number of nodes in the array expression graph and the number
of fused loop nests. Compilation is required only once for each distinct array
expression within an application run. To avoid repeated compilation across
runs, we cache the mapping from the IR to the generated GPU kernels, allowing
previously compiled kernels to be reused when the corresponding cache entry
is available.

\section{Related Work}\label{sec:related_work}
DG-FEMs~\cite{hesthaven2007nodal,giraldo2020element,cockburn2003dgfemintro} are
widely used to solve conservation laws because they combine geometric
flexibility~\cite{engsigkarup2006nodal}, high-order
accuracy~\cite{bassi2005euler}, robust treatment of sharp
gradients~\cite{cockburn1989tvb}, and efficient distributed-memory
parallelization~\cite{keyes2000parallel,noels2008dgfemparallel,komatitsch2010seismi}.
These advantages have motivated the development of numerous DG-FEM solvers.
DG-FEM solvers in the literature generally follow one of two implementation
approaches: either compiling descriptions written in a domain-specific language
(DSL) or composing predefined implementations of primitive operations provided
by a library.

The Unified Form Language (UFL)~\cite{alnaes2012ufl} is an example of a DSL
supported by toolkits such as \textsc{Firedrake}~\cite{rathgeber2016firedrake},
\textsc{FEniCS}~\cite{alnaes2015fenics}, and
\textsc{Dune}~\cite{sander2020dune}. Form
compilers~\cite{kirby2006ffc,logg2012ffc,homolya2018tsfc} translate variational
forms expressed in UFL into low-level computational kernels. The generation and
optimization of such kernels have been studied for both
CPUs~\cite{kempf2020duneopt,vecstudy2020sun} and
GPUs~\cite{markall2013pyop2gpu,pachev2026fenicsx,kulkarni2026codegen}. Beyond
UFL, NektarIR~\cite{erasmiejones2026nektarir} proposes an MLIR dialect for FEM
fields, and Seisol~\cite{uphoff2020yateto} lowers FEM operators using a tensor
intermediate representation based on Einstein index notation.

The second approach relies on libraries that provide implementations of common
operations, such as weak differentiation, lifting, and flux evaluation. Examples
include \textsc{MFEM}~\cite{mfem2021anderson},
\textsc{libParanumal}~\cite{chalmers4libparanumal},
\textsc{hedge}~\cite{klockner2009nodal}, \textsc{deal.II}~\cite{arndt2021deal},
\textsc{NekRS}~\cite{fischer2022nekrs}, and
\textsc{libCEED}~\cite{libceed-dev-site}. High-performance implementations have
also been developed for specific application domains, including
acoustics~\cite{melander2020massive} and incompressible Navier--Stokes
flow~\cite{kronbichler2016ins,karakus2019gpuins}.

Both approaches can make it difficult to integrate user-defined computations,
such as terms arising from thermochemistry~\cite{cisneros2022flow} or integral
methods~\cite{kirby2021nonlocal}. Direct support may be limited to simple
operations, such as elementwise arithmetic, while more general computations,
when supported, can incur substantial overhead. This difficulty stems from the
boundary between the abstractions provided by the solver and the external
computations supplied by the user. Array programming avoids this boundary: both
the DG-FEM operators and the user-defined computations are expressed as
operations on multidimensional arrays, and can therefore be represented and
optimized together.

Whether this uniformity translates into performance depends on how the array
system is implemented. Systems such as \textsc{NumPy}~\cite{oliphant2006guide},
\textsc{CuPy}~\cite{okuta2017cupy}, and \textsc{MATLAB}~\cite{matlab2012matlab}
use eager evaluation, i.e., the array produced by an operation is allocated and
populated immediately. This facilitates interactive inspection of array values,
but it can incur substantial overhead through repeated allocation and the memory
traffic required to read and write intermediate arrays. Lazy evaluation
mitigates these overheads by capturing a representation of the full computation
before compiling it. Examples of such systems include
\textsc{JAX}~\cite{frostig2018compiling},
\textsc{torch.fx}~\cite{james2022torchfx},
\textsc{Bohrium}~\cite{kristensen2013bohrium}, and
\textsc{Theano}~\cite{theano2016}, while \textsc{Julia}~\cite{bezanson2017julia}
relies on just-in-time compilation of array code. Compiling array computations
in this way enables optimizations such as loop
fusion~\cite{kennedy1994maximizing}, array
contraction~\cite{darte2005complexity}, and loop tiling.

Array programming has previously been used to implement DG-FEM solvers. The
textbook by Hesthaven and Warburton~\cite{hesthaven2007nodal} provides
supplementary \textsc{MATLAB} implementations. Ranocha et
al.~\cite{ranocha2023dgfemjulia,ranocha2025cfd} developed entropy-stable DG
solvers in \textsc{Julia}, addressing formulations with comparatively high
arithmetic intensity. Yeo et al.~\cite{yeo2024dgfemjulia} implemented a DG-FEM
solver in \textsc{JAX} to integrate CFD simulations with machine-learning
workflows and automatic differentiation. These solvers demonstrate the
expressiveness of array programming for DG-FEM, but attaining high performance
remains a challenge. As discussed in Section~\ref{sec:introduction}, the large
transformation search space and the absence of accurate cost models prevent
general-purpose array systems from consistently attaining near-roofline
performance for DG-FEM workloads.

To the best of our knowledge, no existing array-programming framework provides a
general mechanism for applying DG-FEM-specific transformations to traced array
computations while delivering performance comparable to hand-optimized
implementations. In this work, we address this gap by introducing a sequence of
transformations that lowers array computations traced from array-based DG-FEM
solvers to optimized native code. Because user-defined computations are
represented in the same intermediate representation as the rest of the solver,
they are lowered by the same sequence of transformations.

\section{Limitations}
We identify two key limitations of our approach. First, the applicability of our
term rewrites depends on the structure of the input array expression graph.
Array programming systems permit mathematically equivalent computations to be
expressed in structurally different forms, not all of which match the patterns
recognized by our rewrites. Equality saturation~\cite{tate2009equalitysat} could
broaden the class of expression graphs amenable to these transformations by
exposing equivalent representations. Our current implementation addresses this
limitation pragmatically by providing common DG-FEM operations through which
users specify weak forms, producing expression graphs that expose the patterns
targeted by the rewrites in Section~\ref{sec:algorithm}.

Second, support for composing external computations with DG-FEM numerics does
not imply that those computations will be optimized equally effectively.
Although the system described in Section~\ref{sec:system_overview} permits
such composition through array expressions, the transformations in
Section~\ref{sec:algorithm} target computational structures expressed through
elementwise operations, einsums, and indexing. External computations that do
not expose these structures may require additional optimization strategies.
Consequently, the performance benefits for coupled applications, including
those involving thermochemistry or integral methods, must be assessed for the
specific computational formulation.

\section{Conclusions}
We have presented a DG-FEM software system based on multidimensional array
programming that separates the specification of numerical methods from
hardware-specific optimization. By representing degrees of freedom as
multidimensional arrays, the system enables practitioners to express DG-FEM
operators at a high level and compose them with external computations. Our
lazy-evaluation array system applies DG-FEM-specific transformations to lower
the resulting array expression graphs to high-performance GPU kernels.
Experiments demonstrate substantial speedups over general-purpose array systems,
including \textsc{JAX} and \textsc{CuPy}, and DOF throughput comparable to that
of the hand-optimized \textsc{libParanumal} implementation for the acoustics RHS
operator. These results demonstrate that high-level array abstractions can
support composable DG-FEM implementations while achieving performance comparable
to hand-optimized GPU code for the evaluated workload.

A key question we are currently exploring is whether a tight roofline model can
be formulated for the class of DG-FEM array expression graphs, as na\"{i}ve
roofline models accounting only for the data transfers of the inputs and outputs
of the expression graph yield overly optimistic throughput bounds that are too
loose to be practically useful.

\appendix
\section{Code Availability}\label{app:code-availability}
To ensure reproducibility, we provide a DOI for an archived version of the
software used to generate the results presented in this article. The software
utilized to obtain the empirical data in Section~\ref{sec:experimental-results}
has been archived on Zenodo~\cite{kulkarni2026actxdgfemsuite}. Detailed
installation instructions are provided in the README file included in the
archived records. All contents of the archive are distributed under the MIT
License.

\fi

\ifpaperbuild\else

\section{Definitions of the \texorpdfstring{$\mathsf{IndexFuse}$}{IndexFuse} and
\texorpdfstring{$\mathsf{FoldIndex}$}{FoldIndex}
rewrites}\label{app:index-fuse}
This section supplements
Section~\mainref{sec:algorithm:indirection_fusion}. We first
summarize \textsc{NumPy}'s indexing modes and then define the
$\mathsf{IndexFuse}$ and $\mathsf{FoldIndex}$ rewrites, using the notation of
Section~\mainref{sec:background_rewriting}.

\paragraph{Indexing modes}
\textsc{NumPy} indexing supports three indexing modes. \emph{Basic
indexing} uses only integer literals and slices. \emph{Contiguous advanced
indexing} includes at least one integer index array, with all axes indexed by
integer arrays or integer literals forming a contiguous segment. In contrast,
in \emph{noncontiguous advanced indexing}, the axes indexed by integer arrays
or integer literals are separated by slice axes.
Table~\ref{tab:indexing-examples} illustrates the three modes. In advanced indexing, the integer index arrays broadcast to a
common index space. Contiguous advanced indexing inserts the broadcasted axes at
the position of the indexed axes, whereas noncontiguous advanced indexing places
them before the remaining slice axes.

\begin{table}[t]
  \centering
  \footnotesize
  \begin{tabular}{@{}lll@{}}
    \toprule
    Indexing Expression
    & Output shape
    & Indexing Map \\
    \midrule
    $X[:,::2,1]$
    & $(2,2,8)$
    & $Y[i,j,k]=X[i,2\cdot j,1,k]$ \\
    \addlinespace
    $X[:,I,J]$
    & $(2,5,7,8)$
    & $Y[i,j,k,\ell]=X[i,I[j,k],J[k],\ell]$ \\
    \addlinespace
    $X[:,I,:,J]$
    & $(5,7,2,6)$
    & $Y[i,j,k,\ell]=X[k,I[i,j],\ell,J[j]]$ \\
    \bottomrule
  \end{tabular}
  \caption{Examples of \textsc{NumPy}-style indexing with a source array $X$
    of shape $(2,4,6,8)$ and integer index arrays $I$ and $J$ of shapes $(5,7)$
    and $(7,)$, respectively. For each indexing expression, $Y$ denotes the
    result, and the final column specifies the elementwise indexing map.
  Omitted trailing axes are indexed by full slices.}
  \label{tab:indexing-examples}
\end{table}

\paragraph{The \texorpdfstring{$\mathsf{IndexFuse}$}{IndexFuse} rewrite}
$\mathsf{IndexFuse}$ moves indexing through an unmaterialized array operation
to its operands. Repeated application aims to push indexing back to
materialized arrays. The rule is
\begin{equation}
  \label{eq:define-idx-fuse}
  \begin{aligned}[t]
    \mathsf{IndexFuse}\colon\quad
    & \operatorname{index}\!\left(
      \boldsymbol{s}; f\!\left(x_1, x_2, \ldots, x_n\right)
    \right)
    \\
    & \quad\longrightarrow f'\!\left(
      \operatorname{index}\!\left(\boldsymbol{s}_1'; x_1\right), \ldots,
      \operatorname{index}\!\left(\boldsymbol{s}_n'; x_n\right)
    \right),
  \end{aligned}
\end{equation}
where $x_1,\ldots,x_n$ are pattern variables denoting multidimensional arrays,
$\boldsymbol{s}$ is a pattern variable denoting an indexing tuple, and $f$
denotes an array operation. The rule applies only when $f(x_1,\ldots,x_n)$ is
unmaterialized and indexing can be propagated without changing the result. The
construction of $f'$ and the operand-specific indexing tuples
$\boldsymbol{s}_1',\ldots,\boldsymbol{s}_n'$ is described next.

\paragraph{Construction of \texorpdfstring{$f'$}{f'} and
\texorpdfstring{$\boldsymbol{s}_j'$}{s'}}
The construction depends on the semantics of $f$, including any broadcasting or
reductions. We describe it in two cases, which correspond to the first two
steps of Example~\mainref{ex:idx-fuse}.

\paragraph{Case 1: \texorpdfstring{$f$}{f} is an elementwise operation}
For an elementwise operation $f$, such as addition, multiplication, or
conditional selection, indexing is propagated to the operands, with indices
adjusted to preserve the value and broadcasting semantics. We perform the index
adjustments with the help of two operations available in \textsc{NumPy},
namely, the $\operatorname{expandDims}$ and $\operatorname{transpose}$
operations. $\operatorname{expandDims}(\boldsymbol{d};x)$ inserts unit-length
axes at the output positions specified by $\boldsymbol{d}$, and
$\operatorname{transpose}(\boldsymbol{t};x)$ permutes the axes of $x$ according
to $\boldsymbol{t}$. With these operations, the right-hand side
of~\eqref{eq:define-idx-fuse} becomes
\[
  f(z_1,\ldots,z_n),
  \qquad
  z_j = \operatorname{transpose}\bigl(\boldsymbol{t}_j;
    \operatorname{expandDims}\bigl(\boldsymbol{d}_j;
      \operatorname{index}(\boldsymbol{s}_j';x_j)\bigr)\bigr).
\]
For each operand $x_j$, we apply the indexing tuple $\boldsymbol{s}_j'$,
insert unit-length axes at the positions in $\boldsymbol{d}_j$, and permute
the axes of the expanded array according to $\boldsymbol{t}_j$. Together, these
adjustments preserve operand broadcasting and the output-axis order. Identity
transposes and dimension expansion with an empty tuple are simplified away.

As an illustration,
let $X$ and $Y$ have shapes $(N,N)$ and $(N,N,N,N)$, respectively, and let $I$,
$J$, and $K$ be one-dimensional integer arrays of length $M$ with valid,
nonnegative indices. Then
\[
  (X+Y)[I,:,J,K]
  \longrightarrow
  \operatorname{expandDims}\left((1,);X[J,K]\right)+Y[I,:,J,K],
\]
where the inserted unit-length axis allows $X[J,K]$ to broadcast over the
remaining slice axis of $Y[I,:,J,K]$.

\paragraph{Case 2: \texorpdfstring{$f$}{f} is an indexing operation}
When $f$ is itself an indexing operation, i.e., $n=1$ and
$f(x)=\operatorname{index}(\boldsymbol{r};x)$ for an indexing tuple
$\boldsymbol{r}$, $\mathsf{IndexFuse}$ composes the two index specifications,
replacing the nested indexing operations with a single indexing operation,
followed by an axis permutation if required:
\[
  \operatorname{index}\left(\boldsymbol{s};
  \operatorname{index}(\boldsymbol{r};x)\right)
  \longrightarrow
  \operatorname{transpose}\left(\boldsymbol{t};
  \operatorname{index}(\boldsymbol{s}';x)\right).
\]
The composed specification $\boldsymbol{s}'$ and axis permutation
$\boldsymbol{t}$ are derived from $\boldsymbol{s}$ and
$\boldsymbol{r}$. The transpose restores the output-axis order when
required and is simplified away for the identity permutation.
Table~\ref{tab:idx-composition-examples} illustrates these compositions.

\begin{table}[t]
  \centering
  \footnotesize
  \begin{tabular}{@{}ll@{}}
    \toprule
    Original expression & Rewrite using $\mathsf{IndexFuse}$ \\
    \midrule
    $A[::2][::3]$ & $A[::6]$ \\
    $B[I][J]$ & $B[I[J]]$ \\
    $C[I,J,::2,::3][K,:,L]$ & $C[I[K],J[K],::2,3L]$ \\
    $C[:,:,I,:][:,J,:,K]$
    &
    $\operatorname{transpose}\bigl((1,0,2);C[:,J^{\prime},I,K^{\prime}]\bigr)$
    \\
    \bottomrule
  \end{tabular}
  \caption{Examples of indexing composition. Arrays $A$, $B$, and $C$ have
    shapes $(N,)$, $(N,N)$, and $(N,N,N,N)$, respectively. Integer index arrays
    $I$, $J$, $K$, and $L$ have shape $(M,)$, and all indices are assumed to be
    nonnegative and in bounds for each operation. In the final example,
    $J^{\prime}=\operatorname{expandDims}((1,);J)$ and
  $K^{\prime}=\operatorname{expandDims}((1,);K)$ have shape $(M,1)$.}
  \label{tab:idx-composition-examples}
\end{table}

\paragraph{The \texorpdfstring{$\mathsf{FoldIndex}$}{FoldIndex} rewrite}
Composing two index specifications may introduce expressions involving the
index arrays themselves, such as $I[J]$ in
Table~\ref{tab:idx-composition-examples}. When their values are known at compile
time, these expressions need not be evaluated at run time.
$\mathsf{FoldIndex}$ replaces each such statically evaluable index
expression with a literal containing its value:
\begin{equation}
  \begin{aligned}[t]
    \mathsf{FoldIndex}\colon\quad
    & \operatorname{index}\!\left(
      (s_1,\ldots,s_k,\ldots,s_m); x
    \right)
    \\
    & \quad\longrightarrow \operatorname{index}\!\left(
      (s_1,\ldots,\operatorname{literal}(l),\ldots,s_m); x
    \right),
  \end{aligned}
\end{equation}
where $x$ denotes an array, $(s_1,\ldots,s_m)$ denotes the entries of an
indexing tuple, and $s_k$ is a nonliteral array-valued index expression that can
be evaluated at compile time. The literal value $l$ is the result of that
evaluation.

\section{Transformation spaces for Batched Einsum Loop
Nests}\label{app:batched-einsum-transformation-spaces}
For the DG-FEM operators evaluated in
Section~\mainref{sec:experimental-results}, our lowering
pipeline encounters four types of batched einsum expressions, corresponding to
the gradient of a scalar field, the divergence of a vector field, the
application of the face-mass operator, and cross products of vector fields.
This section presents pseudocode for each of these four classes of batched
einsum expressions.

Throughout this section, $N_e$ denotes the number of mesh elements, $N_p$ the
number of volume degrees of freedom per element and $N_{fp}$ denotes the number
surface degrees of freedom per face. We use \texttt{tIdx.x}, \texttt{tIdx.y},
and \texttt{bIdx.x} as abbreviations for \texttt{threadIdx.x},
\texttt{threadIdx.y}, and \texttt{blockIdx.x}, respectively. All
array indices are
zero-based, and slices are half-open. The operation $\operatorname{fma}(a,b,c)$
denotes fused multiply--add, and \textsc{BlockBarrier} denotes synchronization
of all threads in a block.

\subsection{Gradient of a scalar field}\label{sec:scalar-field-gradient}
Algorithm~\ref{alg:grad_components} evaluates the three spatial components of
the gradient of a scalar field. The positive integer tuning parameters $R_e$,
$S_e$, $T_i$, and $T_j$ specify, respectively, the number of elements per
thread, the number of threads along the element dimension, and the tile sizes
along the test and trial dimensions. Each block contains $T_i\times S_e$ threads
and processes $R_eS_e$ elements. In the pseudocode, ``for each $q\in\{x,y,z\}$''
denotes separate statements that are expanded at code-generation time.

\begin{algorithm}[tb]
  \caption{Transform space for evaluating 3D gradient components}
  \label{alg:grad_components}
  \small
  \begin{algorithmic}
    \Require Compile-time parameter $N_p$; element count $N_e$
    \Require Tuning parameters $R_e,S_e,T_i,T_j$ (compile-time constants)
    \Require Scalar-field evaluator $u(e,i)$, $0\leq e<N_e$, $0\leq i<N_p$
    \Require Reference derivatives $D(r,i,j)$, $0\leq r<3$, $0\leq i,j<N_p$
    \Require Geometric factors $J_q(r,e)$, $q\in\{x,y,z\}$, $0\leq
    r<3$, $0\leq e<N_e$
    \Ensure Derivative arrays $\partial_q u$ of shape $(N_e,N_p)$,
    $q\in\{x,y,z\}$
    \State $N_i\gets\lceil N_p/T_i\rceil$; $N_j\gets\lceil N_p/T_j\rceil$
    \State $e_b\gets R_eS_e\,\texttt{bIdx.x}$; $e_t\gets
    e_b+R_e\,\texttt{tIdx.y}$
    \State Allocate private $Du^{\mathrm{acc}}[R_e,N_i,3]\gets 0$ and
    shared $u^{\mathrm{local}}[R_eS_e,T_j]$
    \Statex \texttt{// --------- (1) Compute reference derivatives ----------}
    \For{$t_j=0,\ldots,N_j-1$}
    \State Cooperatively load $u^{\mathrm{local}}[:,:]\gets
    u(e_b:e_b+R_eS_e,\;T_jt_j:T_j(t_j+1))$
    \State \textsc{BlockBarrier}()
    \State Allocate private $u^{\mathrm{priv}}[R_e,T_j]$
    \State $u^{\mathrm{priv}}[:,:]\gets
    u^{\mathrm{local}}[R_e\,\texttt{tIdx.y}:R_e(\texttt{tIdx.y}+1),\;:]$
    \State \textsc{BlockBarrier}()
    \For{$t_i=0,\ldots,N_i-1$; $j=0,\ldots,T_j-1$; $r=0,1,2$}
    \State $i\gets T_it_i+\texttt{tIdx.x}$; $D^{\mathrm{priv}}\gets
    D(r,i,T_jt_j+j)$
    \For{$e=0,\ldots,R_e-1$}
    \State
    $Du^{\mathrm{acc}}[e,t_i,r]\gets\operatorname{fma}(D^{\mathrm{priv}},u^{\mathrm{priv}}[e,j],Du^{\mathrm{acc}}[e,t_i,r])$
    \EndFor
    \EndFor
    \EndFor
    \Statex \texttt{// ------- (2) Transform to physical-coordinates --------}
    \State Allocate private $\partial_q
    u^{\mathrm{priv}}[R_e,N_i]\gets 0$\hfill for each $q\in\{x,y,z\}$
    \For{$e=0,\ldots,R_e-1$; $r=0,1,2$; $q\in\{x,y,z\}$}
    \State $J_q^{\mathrm{priv}}\gets J_q(r,e_t+e)$
    \For{$t_i=0,\ldots,N_i-1$}
    \State $\partial_q
    u^{\mathrm{priv}}[e,t_i]\gets\operatorname{fma}(Du^{\mathrm{acc}}[e,t_i,r],J_q^{\mathrm{priv}},\partial_q
    u^{\mathrm{priv}}[e,t_i])$
    \EndFor
    \EndFor
    \Statex \texttt{// ----------- (3) Store spatial derivatives ------------}
    \For{$e=0,\ldots,R_e-1$; $t_i=0,\ldots,N_i-1$}
    \State $e_g\gets e_t+e$; $i\gets T_it_i+\texttt{tIdx.x}$
    \If{$e_g<N_e$ and $i<N_p$}
    \State $\partial_q u[e_g,i]\gets\partial_q
    u^{\mathrm{priv}}[e,t_i]$\hfill for each $q\in\{x,y,z\}$
    \EndIf
    \EndFor
  \end{algorithmic}
\end{algorithm}

\subsection{Divergence of multiple vector
fields}\label{sec:vector-field-divergence}
Algorithm~\ref{alg:divergence} evaluates the divergences of $B$ vector fields
while reusing geometric factors and reference derivative entries across
outputs. The positive integer tuning parameters $R_e$, $S_e$, $T_i$, and $T_j$
have the same meanings as in Algorithm~\ref{alg:grad_components}; each block
contains $T_i\times S_e$ threads. Here $B$ is a compile-time constant, and
$u_1,\ldots,u_B$ and their outputs are separate arguments. In the pseudocode,
``for each $\ell=1,\ldots,B$'' denotes separate declarations or statements
expanded at code-generation time within the same enclosing loop body.

The geometric factors $J_q(r,e)$ are cached in private storage. Threads then
cooperatively form reference-coordinate fluxes in shared storage, distributing
the trial indices across \texttt{tIdx.x} and the elements across
\texttt{tIdx.y}. Each reference derivative entry is loaded once per thread
and reused across its $R_e$ elements and all $B$ outputs.

\begin{algorithm}[tb]
  \caption{Transform space for evaluating 3D divergences of multiple
  vector fields}
  \label{alg:divergence}
  \small
  \begin{algorithmic}
    \Require Compile-time parameters $N_p,B$; element count $N_e$
    \Require Tuning parameters $R_e,S_e,T_i,T_j$ (compile-time constants)
    \Require Vector-field evaluators $u_1,\ldots,u_B$:
    $u_\ell(q,e,j)$, $q\in\{x,y,z\}$, $0\leq e<N_e$, $0\leq j<N_p$
    \Require Reference derivatives $D(r,i,j)$, $0\leq r<3$, $0\leq i,j<N_p$
    \Require Geometric factors $J_q(r,e)$, $q\in\{x,y,z\}$, $0\leq
    r<3$, $0\leq e<N_e$
    \Ensure Divergence arrays $\operatorname{div}u_\ell$ of shape
    $(N_e,N_p)$ for each $\ell=1,\ldots,B$
    \State $N_i\gets\lceil N_p/T_i\rceil$; $N_j\gets\lceil N_p/T_j\rceil$
    \State $e_b\gets R_eS_e\,\texttt{bIdx.x}$; $e_t\gets
    e_b+R_e\,\texttt{tIdx.y}$
    \State Allocate private
    $(\operatorname{div}u_\ell)^{\mathrm{priv}}[R_e,N_i]\gets 0$ for
    each $\ell=1,\ldots,B$
    \State Allocate shared $(Ju_\ell)^{\mathrm{local}}[3,R_eS_e,T_j]$
    for each $\ell=1,\ldots,B$
    \Statex \texttt{// ---------- (1) Cache geometric factors ---------------}
    \State Allocate private $J_q^{\mathrm{priv}}[R_e,3]$ for each
    $q\in\{x,y,z\}.$
    \For{$e=0,\ldots,R_e-1$; $r=0,1,2$}
    \State $J_q^{\mathrm{priv}}[e,r]\gets J_q(r,e_t+e)$\hfill for each
    $q\in\{x,y,z\}.$
    \EndFor
    \For{$t_j=0,\ldots,N_j-1$}
    \Statex \hspace{\algorithmicindent}\texttt{// ---------- (2)
    Compute the contraction of $J, u$ -----------}
    \State Cooperatively compute $(Ju_\ell)^{\mathrm{local}}[:,:,:]$
    for each $\ell=1,\ldots,B$, with row $e$ computed by threads with
    $\texttt{tIdx.y}=\lfloor e/R_e\rfloor$, where
    \Statex \hspace{\algorithmicindent} $\displaystyle
    (Ju_\ell)^{\mathrm{local}}[r,e,j]\gets\sum_{q\in\{x,y,z\}}J_q^{\mathrm{priv}}[e\bmod R_e,r]\,u_\ell(q,e_b+e,T_j\cdot t_j + j)$.
    \State \textsc{BlockBarrier}()
    \Statex \hspace{\algorithmicindent}\texttt{// ---- (3) Accumulate
    $\operatorname{div} u$ from the $j-th$ input tile ------}
    \For{$r=0,1,2$}
    \State Allocate private $(Ju_\ell)^{\mathrm{priv}}[R_e,T_j]$ for
    each $\ell=1,\ldots,B$
    \For{$e=0,\ldots,R_e-1$; $j=0,\ldots,T_j-1$}
    \State $(Ju_\ell)^{\mathrm{priv}}[e,j]\gets
    (Ju_\ell)^{\mathrm{local}}[r,R_e\,\texttt{tIdx.y}+e,j]$\hfill for each
    $\ell=1,\ldots,B$.
    \EndFor
    \For{$t_i=0,\ldots,N_i-1$; $j=0,\ldots,T_j-1$}
    \State $i\gets T_it_i+\texttt{tIdx.x}$; $D^{\mathrm{priv}}\gets
    D(r,i,T_jt_j+j)$
    \For{$e=0,\ldots,R_e-1$}
    \State $(\operatorname{div}u_\ell)^{\mathrm{priv}}[e,t_i] \gets
    \operatorname{fma}\bigl(D^{\mathrm{priv}},(Ju_\ell)^{\mathrm{priv}}[e,j],(\operatorname{div}u_\ell)^{\mathrm{priv}}[e,t_i]\bigr)$
    \Statex \hfill for each $\ell=1,\ldots,B$.
    \EndFor
    \EndFor
    \EndFor
    \State \textsc{BlockBarrier}()
    \EndFor
    \Statex \texttt{// ------------- (4) Store divergences -----------------}
    \For{$e=0,\ldots,R_e-1$; $t_i=0,\ldots,N_i-1$}
    \State $e_g\gets e_t+e$; $i\gets T_it_i+\texttt{tIdx.x}$
    \If{$e_g<N_e$ and $i<N_p$}
    \State
    $\operatorname{div}u_\ell[e_g,i]\gets(\operatorname{div}u_\ell)^{\mathrm{priv}}[e,t_i]$
    \hfill for each $\ell=1,\ldots,B$.
    \EndIf
    \EndFor
  \end{algorithmic}
\end{algorithm}

\subsection{Lift Operator for multiple fields}\label{sec:lift-transform}
Algorithm~\ref{alg:lift} applies the lift operator to $B$ surface fields and
adds the results to the corresponding volume fields. Let $N_f$ denote the
number of faces per element. Since $N_p<N_fN_{fp}$ for all cases considered,
each block contains $N_fN_{fp}\times S_e$ threads and processes $S_e$
elements, where $S_e$ is a positive integer tuning parameter. Threads
first stage the
geometrically weighted surface fields in shared storage, then contract them
with the face-mass operator. Geometric factors and face-mass entries are
reused across all $B$ outputs. As in Algorithm~\ref{alg:divergence},
``for each $\ell=1,\ldots,B$'' denotes statements expanded at
code-generation time for separate field arguments.

\begin{algorithm}[tb]
  \caption{Transform space for applying the lift operator to multiple fields}
  \label{alg:lift}
  \small
  \begin{algorithmic}
    \Require Compile-time parameters $N_p,N_f,N_{fp},B$; element count $N_e$
    \Require Tuning parameter $S_e$ (compile-time constant)
    \Require Surface-field evaluators $u_1,\ldots,u_B$:
    $u_\ell(f,e,j)$, $0\leq f<N_f$, $0\leq e<N_e$, $0\leq j<N_{fp}$
    \Require Volume-field evaluators $\mathrm{tmp}_1,\ldots,\mathrm{tmp}_B$:
    $\mathrm{tmp}_\ell(e,i)$, $0\leq e<N_e$, $0\leq i<N_p$
    \Require Face-mass entries $M(j,f,i)$, $0\leq j<N_{fp}$,
    $0\leq f<N_f$, $0\leq i<N_p$
    \Require Geometric factors $J(f,e)$, $0\leq f<N_f$, $0\leq e<N_e$
    \Ensure Output arrays $\mathrm{lift}_\ell$ of shape $(N_e,N_p)$
    for each $\ell=1,\ldots,B$
    \State $e\gets S_e\,\texttt{bIdx.x}+\texttt{tIdx.y}$;
    $i\gets\texttt{tIdx.x}$
    \State Allocate shared $(Ju_\ell)^{\mathrm{local}}[S_e,N_fN_{fp}]$
    and private $\mathrm{lift}_\ell^{\mathrm{priv}}\gets 0$\hfill for each
    $\ell=1,\ldots,B$
    \Statex \texttt{// --------- (1) Compute the $J u_{\ell}$ contractions ----------}
    \If{$e<N_e$}
    \State $f\gets\lfloor\texttt{tIdx.x}/N_{fp}\rfloor$;
    $j\gets\texttt{tIdx.x}\bmod N_{fp}$
    \State $J^{\mathrm{priv}}\gets J(f,e)$
    \State $(Ju_\ell)^{\mathrm{local}}[\texttt{tIdx.y},\texttt{tIdx.x}]
    \gets J^{\mathrm{priv}}u_\ell(f,e,j)$\hfill for each $\ell=1,\ldots,B$
    \EndIf
    \State \textsc{BlockBarrier}()
    \Statex \texttt{// -- (2) Contract with the reference lifting matrix ---}
    \If{$e<N_e$ and $i<N_p$}
    \For{$k=0,\ldots,N_fN_{fp}-1$}
    \State $f\gets\lfloor k/N_{fp}\rfloor$; $j\gets k\bmod N_{fp}$
    \State $M^{\mathrm{priv}}\gets M(j,f,i)$
    \State $\mathrm{lift}_\ell^{\mathrm{priv}}\gets\operatorname{fma}\bigl(
    (Ju_\ell)^{\mathrm{local}}[\texttt{tIdx.y},k],M^{\mathrm{priv}},\mathrm{lift}_\ell^{\mathrm{priv}}\bigr)$
    \hfill for each $\ell=1,\ldots,B$
    \EndFor
    \State
    $\mathrm{lift}_\ell[e,i]\gets\mathrm{tmp}_\ell(e,i)+\mathrm{lift}_\ell^{\mathrm{priv}}$
    for each $\ell=1,\ldots,B$
    \EndIf
  \end{algorithmic}
\end{algorithm}

\subsection{Partial derivatives for the 3D curl}\label{sec:vector-field-cross-product}
Algorithm~\ref{alg:cross_product_components} evaluates the six off-diagonal
spatial derivatives of a vector field used to form its curl. It follows the same
tiling and element assignment as Algorithm~\ref{alg:grad_components}, with
$T_i\times S_e$ threads per block and $R_eS_e$ elements per block. Reference
derivative entries are reused across all three field components, and geometric
factors are reused across the required physical derivatives. Here $p$ labels a
vector component and $q$ a differentiation direction; only pairs $p\ne q$ are
needed. Statements specified for each component or component pair are expanded
at code-generation time. The algorithm stores the six derivatives separately;
their pairwise differences forming $\nabla\times u$ are not included.

\begin{algorithm}[tb]
  \caption{Transform space for evaluating the partial derivatives for the 3D curl}
  \label{alg:cross_product_components}
  \small
  \begin{algorithmic}
    \Require Compile-time parameter $N_p$; element count $N_e$
    \Require Tuning parameters $R_e,S_e,T_i,T_j$ (compile-time constants)
    \Require Vector-field evaluators $u_p(e,i)$, $p\in\{x,y,z\}$,
    $0\leq e<N_e$, $0\leq i<N_p$
    \Require Reference derivatives $D(r,i,j)$, $0\leq r<3$, $0\leq i,j<N_p$
    \Require Geometric factors $J_q(r,e)$, $q\in\{x,y,z\}$,
    $0\leq r<3$, $0\leq e<N_e$
    \Ensure Derivative arrays $\partial_q u_p$ of shape $(N_e,N_p)$
    for each $p,q\in\{x,y,z\}$ with $p\ne q$
    \State $N_i\gets\lceil N_p/T_i\rceil$; $N_j\gets\lceil N_p/T_j\rceil$
    \State $e_b\gets R_eS_e\,\texttt{bIdx.x}$; $e_t\gets
    e_b+R_e\,\texttt{tIdx.y}$
    \State Allocate private $Du_p^{\mathrm{acc}}[R_e,N_i,3]\gets 0$ and
    shared $u_p^{\mathrm{local}}[R_eS_e,T_j]$ for each $p\in\{x,y,z\}$
    \Statex \texttt{// --------- (1) Compute reference derivatives ----------}
    \For{$t_j=0,\ldots,N_j-1$}
    \State Cooperatively load $u_p^{\mathrm{local}}[:,:]\gets
    u_p(e_b:e_b+R_eS_e,\;T_jt_j:T_j(t_j+1))$ for each $p\in\{x,y,z\}$
    \State \textsc{BlockBarrier}()
    \State Allocate private $u_p^{\mathrm{priv}}[R_e,T_j]$
    for each $p\in\{x,y,z\}$
    \State $u_p^{\mathrm{priv}}[:,:]\gets
    u_p^{\mathrm{local}}[R_e\,\texttt{tIdx.y}:R_e(\texttt{tIdx.y}+1),\;:]$
    for each $p\in\{x,y,z\}$
    \State \textsc{BlockBarrier}()
    \For{$t_i=0,\ldots,N_i-1$; $j=0,\ldots,T_j-1$; $r=0,1,2$}
    \State $i\gets T_it_i+\texttt{tIdx.x}$; $D^{\mathrm{priv}}\gets
    D(r,i,T_jt_j+j)$
    \For{$e=0,\ldots,R_e-1$}
    \State $Du_p^{\mathrm{acc}}[e,t_i,r]\gets\operatorname{fma}\bigl(
    D^{\mathrm{priv}},u_p^{\mathrm{priv}}[e,j],Du_p^{\mathrm{acc}}[e,t_i,r]\bigr)$
    \Statex \hfill for each $p\in\{x,y,z\}$
    \EndFor
    \EndFor
    \EndFor
    \Statex \texttt{// ------- (2) Transform to physical-coordinates --------}
    \State Allocate private $(\partial_q u_p)^{\mathrm{priv}}[R_e,N_i]\gets 0$
    for each $p,q\in\{x,y,z\}$ with $p\ne q$
    \For{$e=0,\ldots,R_e-1$; $r=0,1,2$}
    \State $J_q^{\mathrm{priv}}\gets J_q(r,e_t+e)$ for each $q\in\{x,y,z\}$
    \For{$t_i=0,\ldots,N_i-1$}
    \State $(\partial_q u_p)^{\mathrm{priv}}[e,t_i]\gets\operatorname{fma}\bigl(
      Du_p^{\mathrm{acc}}[e,t_i,r],J_q^{\mathrm{priv}},(\partial_q
    u_p)^{\mathrm{priv}}[e,t_i]\bigr)$
    \Statex \hfill for each $p,q\in\{x,y,z\}$ with $p\ne q$
    \EndFor
    \EndFor
    \Statex \texttt{// ----------- (3) Store spatial derivatives ------------}
    \For{$e=0,\ldots,R_e-1$; $t_i=0,\ldots,N_i-1$}
    \State $e_g\gets e_t+e$; $i\gets T_it_i+\texttt{tIdx.x}$
    \If{$e_g<N_e$ and $i<N_p$}
    \State $\partial_q u_p[e_g,i]\gets(\partial_q u_p)^{\mathrm{priv}}[e,t_i]$
    \hfill for each $p,q\in\{x,y,z\}$ with $p\ne q$
    \EndIf
    \EndFor
  \end{algorithmic}
\end{algorithm}

\fi

\ifsupplementbuild\else
\ifarxivbuild\clearpage\fi
\section*{Acknowledgments}
The authors' research was funded by the US National Science Foundation under
awards SHF-1911019 and OAC-1931577, by the US Department of Energy under award
number DE-NA0003963, as well as by the Siebel School of Computing and Data
Science at the University of Illinois at Urbana-Champaign. Any opinions,
findings, and conclusions, or recommendations expressed in this article are
those of the authors and do not necessarily reflect the views of the sponsors.
The sponsors have not approved or endorsed its content.
The work was further supported by Anthropic PBC under the `Claude for Scientists'
program.

During the preparation of this manuscript, the authors used ChatGPT (model Sol
6.1, OpenAI) to correct grammar and refine wording and sentence structure in the
manuscript text, including its \LaTeX{} source, as well as to provide
feedback on and review of the manuscript. The tool was not used to develop
the methodology, conduct the analysis, design the algorithms, or write the
software. The authors take full responsibility for the content of the
manuscript.

\bibliographystyle{siamplain}
\bibliography{references}
\fi

\end{document}